%% file: main.tex
\documentclass[camera,letterpaper,nomarginnotes,nonarrowgutter]{jpaper}

\include{src/macros}

\def\BibTeX{{\rm B\kern-.05em{\sc i\kern-.025em b}\kern-.08em
    T\kern-.1667em\lower.7ex\hbox{E}\kern-.125emX}}

\usepackage{footmisc}

\title{Demystifying the Microarchitectural Bottlenecks \\ of Agentic Coding Workloads using Sisyphus: \\Characterization, Analysis, and Implications for Future CPUs}

    \author{
    Jeferson Morales Mariciano$^{1,2}$ \hspace{0.5em} Tianrui Hu$^{1,3}$ \hspace{0.5em} Giulio Ferraro$^{1,2}$ \hspace{0.5em} Alesio Demiri$^{1,4}$ \vspace{0.2em} \\
    Jianming Cheng$^1$ \hspace{0.5em} Cheng Zhang$^5$ \hspace{0.5em} Bingyang Liu$^5$ \hspace{0.5em} Konstantinos Kanellopoulos$^2$ \vspace{0.4em} \\ %
    Onur Mutlu$^2$ \hspace{0.5em} Javier Picorel$^1$ \hspace{0.5em} Rahul Bera$^1$ \vspace{0.5em} \\
    \normalsize{
        $^1$Huawei Technologies Switzerland AG \hspace{0.5em} $^2$ETH Zürich \hspace{0.5em} $^3$EPFL \hspace{0.5em} $^4$Politecnico di Milano \hspace{0.5em} $^5$Huawei Technologies \hspace{0.5em}
    }
    }

\begin{document}

\maketitle

\thispagestyle{firstpage}

\input{src/00abstract}
\input{src/01introduction}
\input{src/03motivation}  %
\input{src/04related_work}

\input{src/06challenges}

\input{src/07sisyphus}

\input{src/08methodology}

\input{src/11a_uarch_analysis}

\input{src/11b_proc_analysis}

\input{src/11c_arch_analysis}

\input{src/11d_implications} %
\input{src/13other_related}

\input{src/14conclusion}

\input{src/15ack} %

\input{src/bibliography} %

\end{document}

%% file: src/macros.tex
\usepackage{dblfloatfix}
\usepackage{multirow}
\usepackage{booktabs}
\usepackage{array}
\usepackage{algorithm}
\usepackage{eucal}
\PassOptionsToPackage{dvipsnames}{xcolor}
\usepackage{xcolor}
\usepackage{colortbl}

\usepackage[most]{tcolorbox}
\tcbset{before skip=6pt, after skip=6pt}
\definecolor{obscolor}{HTML}{66C2A5}
\definecolor{takecolor}{HTML}{F4A261}
\newtcolorbox[auto counter]{tkx}[2][]{%
  enhanced, center title,
  colframe = #2!55!black,
  colback  = #2!10,
  colbacktitle = #2!25,
  left=0.5pt,
  right=0.5pt,
  bottom=2pt,
  top=0.25pt,
  #1%
}
\newcommand{\figtop}{}
\newcommand{\figcap}{}
\newcommand{\figbot}{}
\newcounter{obs}
\newcommand\observation[1]{%
\refstepcounter{obs}%
\begin{tkx}{obscolor}\noindent\textbf{Obs.~\theobs.} #1\end{tkx}}%
\newcounter{tkw}

\newcounter{hypo}

\definecolor{freakishgreen}{HTML}{0A982B}
\definecolor{urlblue}{HTML}{319dd6}
\usepackage{enumitem}%
\usepackage{fancyhdr}
\usepackage{enumitem}%
\usepackage[noend]{algpseudocode}
\usepackage{datetime}
\newcolumntype{L}[1]{>{\raggedright\let\newline\\\arraybackslash\hspace{0pt}}m{#1}}
\newcolumntype{C}[1]{>{\centering\let\newline\\\arraybackslash\hspace{0pt}}m{#1}}
\newcolumntype{R}[1]{>{\raggedleft\let\newline\\\arraybackslash\hspace{0pt}}m{#1}}
\usepackage{tikz}

\definecolor{mygreen}{HTML}{457B3B}
\definecolor{myblue}{HTML}{2B4ED0}
\definecolor{myorange}{HTML}{D55C26}

\newcommand*\bluecircled[1]{\tikz[baseline=(char.base)]{
            \node[shape=circle,fill,color=myblue,inner sep=1pt] (char) {\textcolor{white}{#1}};}}

\newcommand*\orangesquared[1]{\tikz[baseline=(char.base)]{
            \node[shape=rectangle,rounded corners=1pt,fill,color=myorange,inner sep=1.5pt] (char) {\textcolor{white}{#1}};}} %

\makeatletter
\def\thickhline{%
  \noalign{\ifnum0=`}\fi\hrule \@height \thickarrayrulewidth \futurelet
   \reserved@a\@xthickhline}
\def\@xthickhline{\ifx\reserved@a\thickhline
               \vskip\doublerulesep
               \vskip-\thickarrayrulewidth
             \fi
      \ifnum0=`{\fi}}
\makeatother
\newlength{\thickarrayrulewidth}
\usepackage{pifont}

\newcommand{\paraheading}[1]{\vspace{2pt}\noindent{\textbf{#1}}}
\usepackage[normalem]{ulem}
\newcommand{\implication}[2]{\vspace{2pt}\noindent{\bfseries Implication~#1: {\itshape\uline{#2}}}}
\makeatletter
\def\@subsubsecfont{\sffamily\bfseries}
\makeatother
\def\thickhline{\noalign{\hrule height.8pt}}
\newcolumntype{?}{!{\vrule width 0.8pt}}

\usepackage{setspace}
\usepackage{soul}
\definecolor{schrift}{RGB}{0,73,174}

\usepackage{afterpage}

\usepackage{xhfill}

\setul{0.5ex}{0.3ex}
\setulcolor{blue}

\newif\ifsubmission
\submissiontrue

\newif\ifarxiv
\arxivtrue

\newif\ifreadyforsubmission
\readyforsubmissionfalse
\definecolor{pendingblue}{HTML}{0A84FF}

\DeclareRobustCommand{\approved}[1]{{#1}}

\ifsubmission

    \fancypagestyle{firstpage}
    {
        
        \fancyhf{}
        \fancyfoot{}
        \fancyfoot[C]{\thepage}
    }
\else

    \newcommand{\versionnum}[0]{4.1}
    \fancypagestyle{firstpage}
    {
        \fancyhead[C]{\textcolor{blue}{\emph{Version \versionnum~---~\today, \xxivtime \ UTC}}}
        \fancyfoot[C]{\thepage}
    }
\fi

\usepackage{hyperref}
\hypersetup{
    breaklinks=true,
    colorlinks=true,
    linkcolor=blue,
    citecolor=blue,
    urlcolor=urlblue,
    pdftitle={Demystifying the Microarchitectural Bottlenecks of Agentic Coding Workloads using Sisyphus: Characterization, Analysis, and Implications for Future CPUs},
 }

\newcommand{\workload}{\approved{agentic coding workload}\xspace} %
\newcommand{\agent}{\approved{agent}\xspace} %

\newcommand{\workloads}{\approved{agentic coding workloads}\xspace}
\newcommand{\agents}{\approved{agents}\xspace}

\usepackage[nameinlink]{cleveref}
\crefformat{section}{\S#2#1#3} %
\crefformat{subsection}{\S#2#1#3}
\crefformat{subsubsection}{\S#2#1#3}
\crefrangeformat{section}{\S#3#1#4--\S#5#2#6}
\crefrangeformat{subsection}{\S#3#1#4--\S#5#2#6}
\crefrangeformat{subsubsection}{\S#3#1#4--\S#5#2#6}
\Crefrangeformat{section}{\S#3#1#4--\S#5#2#6}
\Crefrangeformat{subsection}{\S#3#1#4--\S#5#2#6}
\Crefrangeformat{subsubsection}{\S#3#1#4--\S#5#2#6}
\crefmultiformat{section}{\S#2#1#3}{ and~\S#2#1#3}{, \S#2#1#3}{, and~\S#2#1#3}
\crefmultiformat{subsection}{\S#2#1#3}{ and~\S#2#1#3}{, \S#2#1#3}{, and~\S#2#1#3}
\crefmultiformat{subsubsection}{\S#2#1#3}{ and~\S#2#1#3}{, \S#2#1#3}{, and~\S#2#1#3}
\Crefmultiformat{section}{\S#2#1#3}{ and~\S#2#1#3}{, \S#2#1#3}{, and~\S#2#1#3}
\Crefmultiformat{subsection}{\S#2#1#3}{ and~\S#2#1#3}{, \S#2#1#3}{, and~\S#2#1#3}
\Crefmultiformat{subsubsection}{\S#2#1#3}{ and~\S#2#1#3}{, \S#2#1#3}{, and~\S#2#1#3}
\crefname{obs}{Obs.}{Obs.} %
\Crefname{obs}{Obs.}{Obs.}
\crefname{figure}{Fig.}{Figs.} %
\Crefname{figure}{Fig.}{Figs.}
\crefname{hypo}{Hypothesis}{Hypotheses}
\crefname{tkw}{Takeaway}{Takeaways}

\newcommand{\sisyphusurl}{\ifdefined\url\url{https://github.com/Huawei-FroSA/Sisyphus}\else\texttt{https://github.com/Huawei-FroSA/Sisyphus}\fi}
\newcommand{\opensourcesentence}{Sisyphus is open-sourced and freely-available at: \sisyphusurl.}

%% file: src/00abstract.tex
\begin{abstract}
In agentic coding workloads, the execution alternates between a large language model (LLM) \approved{provider}, which serves each LLM call, and a general-purpose CPU, which executes the harness \approved{(i.e., the software layer around the LLM)} and its tools \approved{(e.g., a compiler)}. 
As a result, unlike in conventional LLM serving, the CPU lies on the critical path of an agentic coding workload.
As LLM serving becomes faster, the CPU becomes a critical performance bottleneck\approved{.} 
\approved{Our} study across four real LLM \approved{providers} shows that 
the median CPU share of the end-to-end latency of an agentic coding \approved{workload} increases \approved{from \approved{13.1--26.2}\% at the slowest provider to \approved{50.3--67.3}\% at the fastest}.
\approved{Yet,} the microarchitectural bottlenecks of these workloads on high-performance CPUs are underexplored.

Our goal in this work is to identify these bottlenecks 
and to understand how they differ from those of the benchmarks that architects traditionally use to design CPUs (e.g., SPEC CPU, DCPerf). 
However, profiling these workloads \approved{poses two challenges: (1)} their execution is inherently nondeterministic\approved{, and (2)} no existing method separates the CPU work of the harness from that of its tools across different harnesses.
To overcome these challenges, we develop \textbf{\emph{Sisyphus}}, 
an infrastructure that \approved{replays agentic coding workloads and} \approved{measures the CPU work of the harness and that of the tools separately}. 
\approved{We rigorously validate Sisyphus using a wide range of tasks, LLMs, and harnesses,
and show that it provides reproducible and repeatable executions,
thus enabling stable microarchitectural profiles of \approved{agentic coding workloads}.}

\approved{%
Using Sisyphus, we perform a large-scale microarchitectural characterization study
across 36 tasks, two harnesses, two LLMs, and two types of high-performance CPUs (x86 and ARM),
which leads to 19 key observations and five implications for the design of future CPUs.
\approved{Unlike in the benchmarks that architects traditionally use to design CPUs,
the frontend of a single thread, especially branch prediction, is a key bottleneck of agentic coding workloads:
on both CPUs, they mispredict branches 2.8--4.2$\times$ more often than server workloads.} %
In contrast, neither halving the cores nor simultaneous multithreading (SMT) \approved{changes their median end-to-end latency by more than 0.3\%}.
Thus, future CPUs for agentic coding workloads should strengthen the frontend of a single thread,
starting with the branch prediction \approved{unit}, 
and treat the harness as a first-order design target.}
\opensourcesentence
\end{abstract}

%% file: src/01introduction.tex
\section{Introduction} \label{sec:introduction}

\approved{%
Large language models (LLMs) have enabled the application of artificial intelligence (AI) in various fields, including software engineering~\cite{hou2024llm4se}, deep research~\cite{cheng2025barbarians},
scientific discovery~\cite{novikov2025alphaevolve}, healthcare~\cite{bedi2025testing}\approved{,} and others. 
However, an LLM alone has two key limitations. 
First, it lacks real-time context (e.g., the current content of a code repository)~\cite{lewis2020rag}. 
Second, it can hallucinate and generate plausible but incorrect output~\cite{ji2023hallucination}. 
\approved{The} \emph{agentic AI} paradigm alleviates both limitations 
by connecting an LLM to its environment~\cite{yuan2026agentic, raj2026understandinganalyzingoptimizingagentic}. 
To do so, agentic AI pairs an LLM with a software layer, called a \emph{harness}. 
We call this pair an \emph{agent}. 
While \approved{the} LLM decides the next action of the agent (e.g., read a file), the harness executes the action with a tool (e.g., a file editor or a shell command) 
and returns the tool output to the LLM. 
The agent repeats this loop until it solves a given problem, \approved{called} a \emph{task}.}

\approved{%
Software engineering is one of the largest application fields of agentic AI today~\cite{hou2024llm4se}. 
In an \emph{agentic coding workload} (i.e., the complete execution of one software engineering task by an agent), 
graphics processing units (GPUs) or other accelerators serve each LLM call. 
Between successive LLM calls, a central processing unit (CPU) executes the harness (e.g., SWE-Agent~\cite{yang2024sweagent}, OpenCode~\cite{opencode}) 
and every tool that the harness invokes (e.g., bash execution, code compilation).
As a result, unlike in conventional LLM serving~\cite{yuan2026agentic, yang2026architectural}, 
the CPU lies on the end-to-end (E2E) critical path\approved{.}}

\approved{%
\paraheading {Key problem.} As LLM serving becomes faster, 
\approved{the CPU becomes a critical performance bottleneck.} 
To demonstrate this, we execute \approved{tasks} from the \approved{SWE-bench Multilingual}~\cite{swebenchmultilingual} benchmark suite with two harnesses (SWE-Agent and OpenCode), 
using four real LLM \approved{providers of GLM 5.2} that differ in \approved{token generation} throughput and time to first token (\Cref{sec:motivation}). 
\approved{From the slowest to the fastest provider, the median CPU share of the E2E latency increases 
from \approved{13.1\%} to \approved{67.3\%} under SWE-Agent and from \approved{26.2\%} to \approved{50.3\%} under OpenCode.} 
}%

\approved{%
\begin{sloppypar}
\approved{Understanding} how an agentic coding workload stresses the CPU microarchitecture 
can guide architects to alleviate this bottleneck in \approved{future CPUs}. 
Thus, \textbf{\emph{our goal}} in this work is to 
(1) identify the microarchitectural bottlenecks of agentic coding workloads on real high-performance CPUs, 
(2) understand how these bottlenecks differ from those of the benchmarks 
that architects traditionally use to design CPUs (e.g., SPEC CPU 2026~\cite{spec2026}), 
and (3) derive implications \approved{for the design of future CPUs}.
\end{sloppypar}
}

\approved{%
\paraheading{Key challenges.}
Profiling agents that pair production-grade harnesses with frontier LLMs, however, poses two key challenges. 
First, an \workload is inherently nondeterministic. 
More specifically, two runs of the same task may receive different LLM responses at different latencies, 
and thus may execute different sequences of LLM calls and tool calls\approved{. Each of these differences can change the microarchitectural profile.} 
Some harnesses (e.g., SWE-Agent~\approved{\cite{yang2024sweagent}}) can record and replay the LLM responses of a run, 
but this mechanism is neither available in every harness nor equivalent across harnesses. 
Second, to gain visibility into the execution of an agent, 
profiling should separate the CPU work of the harness from \approved{that} of the tools. 
Because each harness \approved{executes} its tools differently 
(e.g., SWE-Agent \approved{runs} every tool call in a separate task container, 
whereas OpenCode \approved{runs} several tools inside its own process), 
no existing method separates the two across different harnesses}.

\approved{%
To overcome these two challenges, we develop \emph{\textbf{Sisyphus}},\footnote{
Named after the mythological Greek king who repeatedly rolls the same boulder up the same hill\approved{~\cite{sisyphus_wiki}}.
} 
an infrastructure that \approved{replays} \workloads for microarchitectural profiling on real CPUs. 
During a \emph{live run} with a real LLM provider, Sisyphus records the \emph{trajectory} of an agent, 
i.e., the sequence of LLM calls and tool calls that the agent executes to solve a task, 
including every LLM response and its latency. 
During a \emph{replay run}, Sisyphus re-executes the recorded trajectory \emph{without} the LLM provider: 
it returns each recorded LLM response after its recorded latency, 
and the harness re-executes every tool call on the CPU. 
\approved{Sisyphus measures the CPU work of the harness and that of the tools separately.}
\approved{We rigorously validate Sisyphus using a wide range of tasks, LLMs, and harnesses} (\Cref{sec:validation})
and show that Sisyphus provides \emph{reproducible} executions 
(i.e., a replay run reproduces the microarchitectural profile of its live run) 
and \emph{repeatable} executions 
(i.e., two replay runs of the same trajectory show \approved{the same} microarchitectural profile).}

{\paraheading{\approved{Key analysis results.}} %
\approved{%
Using Sisyphus, we perform a large-scale microarchitectural characterization study of 36 tasks
\approved{from the \approved{SWE-bench Multilingual} benchmark suite~\cite{swebenchmultilingual} that span nine programming languages}.
\approved{We use} three agents that pair production-grade harnesses (SWE-Agent and OpenCode)
with frontier LLMs (GLM 5.2~\approved{\cite{glm5team2026,zai2026glm52}} and Opus 5~\approved{\cite{anthropic2026opus5}}),
on two high-performance CPUs with different instruction set architectures (ISAs): \approved{an x86 machine and an ARM machine}.
\approved{On both machines}, we compare the microarchitectural profile of these agentic coding workloads
against the benchmarks that architects traditionally use to design CPUs:
26 SPEC CPU\approved{~}2026 benchmarks~\cite{spec2026}
and ten Server workloads from DCPerf~\cite{dcperf}, Renaissance~\cite{renaissance}, and DaCapo~\cite{dacapo}.
\approved{We highlight five of our 19 key observations.}}
\approved{%
First, agentic coding workloads spend 1.5--1.7$\times$ more of their Top-Down slots in the Frontend-bound and Bad speculation categories
than the SPEC26 and Server workloads.
Second, branch prediction is a fundamental frontend bottleneck of \workloads \approved{on both ISAs}.
Third, both the harness and the LLM change the microarchitectural bottlenecks of an \workload.
Fourth, agentic coding workloads switch context two to three orders of magnitude more often than the SPEC26 workloads,
and thus execute correspondingly fewer instructions between two context switches.
Fifth, agentic coding workloads run on at most one CPU for most of their busy time.
As such, neither halving the cores nor simultaneous multithreading (SMT) significantly changes their E2E latency \approved{(median $\leq$0.3\%)}.}

\approved{%
\paraheading{Key implications.}
Based on our observations, we draw five key implications \approved{for the design of future CPUs}:
(1) improve the branch prediction \approved{unit} first;
(2) run the harness and the tools on separate cores;
(3) strengthen the frontend of a single thread \approved{before} adding SMT or cores;
(4) \approved{host several agentic coding workloads per server};
and (5) treat the harness as a first-order design target, and include it in CPU benchmarks.}

\vspace{2pt} 
\noindent We make the following key contributions: 
\begin{itemize}[leftmargin=*]
    \item \approved{We quantitatively show that, as LLM serving becomes faster, 
        \approved{the CPU becomes a critical performance bottleneck}
        (\Cref{sec:motivation}).}
    \item \approved{We introduce Sisyphus, the first infrastructure to our knowledge  
        that provides reproducible and repeatable executions of agentic coding workloads across different harnesses, \approved{thus enabling stable microarchitectural profiles of these workloads} (\Cref{sec:sisyphus}).}
    \item \approved{\approved{We perform} a large-scale microarchitectural characterization study \approved{using Sisyphus} 
        across $36$ tasks, two harnesses, two LLMs, and two types of high-performance CPUs (x86 and ARM),
        which leads to 19 key observations
        (\Cref{sec:uarch_analysis,sec:proc_analysis,sec:isa_analysis}).}
    \item \approved{\approved{We draw} five key implications for the design of future CPUs \approved{from our observations},
        the most important of which is to improve the branch prediction \approved{unit} first
        (\Cref{sec:implications}).}
    \item \approved{\opensourcesentence} %
\end{itemize}

%% file: src/03motivation.tex
\section{Motivation and Goal} \label{sec:motivation}
\approved{%
In the \emph{agentic artificial intelligence} (AI) paradigm, an \emph{agent} pairs a large language model (LLM)~\cite{yuan2026agentic, raj2026understandinganalyzingoptimizingagentic} with a software layer, called a \emph{harness}.
The LLM decides the next action (e.g., read a file), and the harness executes it with a tool (e.g., a shell command) and returns the output to the LLM,
until the agent solves a problem, called a \emph{task}.
In an \emph{agentic coding workload} (i.e., the complete execution of one software engineering task by an agent),
graphics processing units (GPUs) or other accelerators serve each LLM call, and a central processing unit (CPU) executes the harness and its tools between successive LLM calls.
Thus, unlike in conventional LLM serving~\cite{yuan2026agentic, yang2026architectural}, the CPU lies on the end-to-end (E2E) critical path.}

\begin{figure}[htbp] 
\figtop
\centering
\includegraphics[width=\columnwidth]{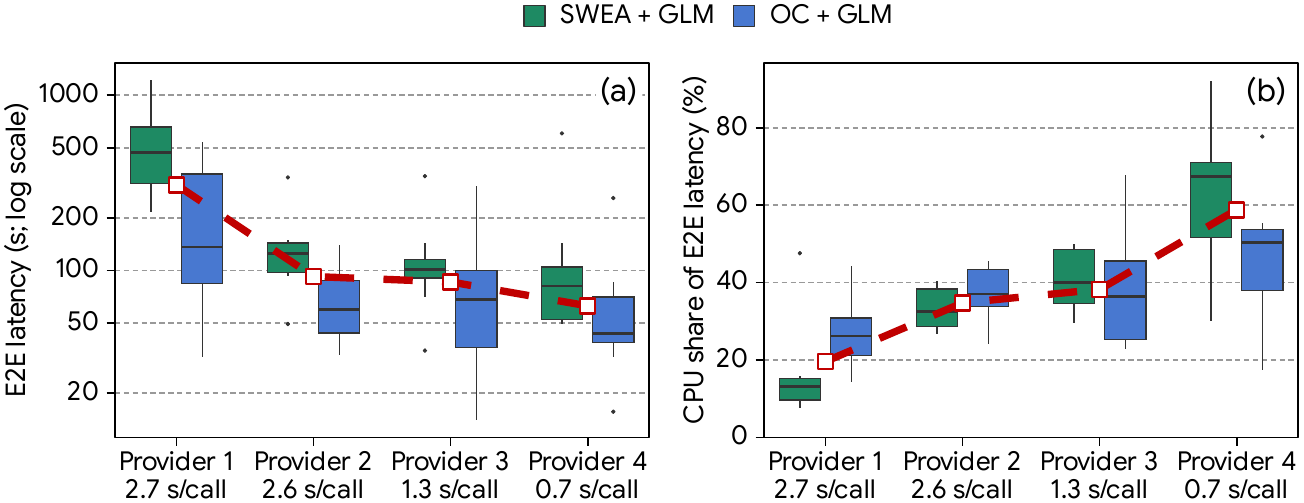}
\caption{
    \approved{(a) End-to-end (E2E) latency and (b) CPU share of the E2E latency of \approved{eight} \approved{randomly picked tasks} 
    under \approved{SWEA\,+\,GLM and OC\,+\,GLM}, 
    \approved{with GLM 5.2} served by four real LLM \approved{providers}, ordered from the slowest (Provider~1) to the fastest (Provider~4).}
}
\label{fig:providers}
\end{figure}

\approved{%
\begin{sloppypar}%
To quantify how much the CPU contributes to the E2E latency, 
we execute \approved{eight} \approved{randomly picked tasks out of the 36 \approved{SWE-bench Multilingual} tasks~\cite{swebenchmultilingual} of our study} (\Cref{sec:workloads})\approved{. 
We use} two production-grade harnesses, SWE-Agent~\cite{yang2024sweagent} (SWEA) and OpenCode~\cite{opencode} (OC). 
Both harnesses use the same LLM, GLM 5.2~\approved{\cite{glm5team2026,zai2026glm52}} \approved{(GLM)}\approved{.} 
\approved{We call these two agents SWEA\,+\,GLM and OC\,+\,GLM.}
\approved{Four \emph{real} LLM providers serve GLM 5.2 through OpenRouter~\cite{openrouter2026web}, 
a service that forwards each LLM call to a chosen LLM provider.} 
\approved{The four providers differ in} token generation throughput and time to first token\approved{.} %
We order the providers from the slowest (Provider~1) to the fastest (Provider~4) 
by their measured time per LLM call: 2.7, 2.6, 1.3, and 0.7 seconds, respectively. 
For each task, we measure two metrics: 
(1) the E2E latency \approved{(i.e.,} the wall-clock time from the start to the end of the task\approved{)}, 
and (2) the \approved{CPU execution time} \approved{(i.e.,} the wall-clock time during which the CPU actively executes the harness or a tool\approved{)}.
\approved{The CPU share of the E2E latency is the CPU execution time divided by the E2E latency. 
\Cref{fig:providers} shows (a) the E2E latency and (b) the CPU share of the E2E latency 
of each agent under each provider as box-and-whisker plots.}\footnote{%
Each box spans the first to the third quartile, 
and the whiskers extend to 1.5$\times$ the interquartile range on each side. 
The horizontal line inside a box marks the median\approved{.} %
The red square marks, for each provider, the average of the two \approved{agent} medians,
and the red dashed line connects these squares across providers.}
\approved{Each provider produces its own trajectory, so \Cref{fig:providers} shows a trend, not a controlled comparison.}\end{sloppypar}}

\approved{%
We make two key observations from \Cref{fig:providers}. 
\approved{First, from the slowest to the fastest provider, the median E2E latency decreases
from 473 to 82 seconds ($5.8\times$) under SWEA\,+\,GLM
and from 142 to 44 seconds ($3.2\times$) under OC\,+\,GLM.
Second, from the slowest to the fastest provider, the median CPU share of the E2E latency increases
from 13.1\% to 67.3\% under SWEA\,+\,GLM and from 26.2\% to 50.3\% under OC\,+\,GLM.}
\approved{We conclude that, as LLM serving becomes faster, the CPU becomes a critical performance bottleneck.}}

\subsection{\approved{Our Goal}} \label{sec:goal}
\approved{%
\approved{Understanding} how an agentic coding workload stresses the CPU microarchitecture 
can guide architects to alleviate this bottleneck in \approved{future CPUs}. 
Thus, \textbf{\emph{our goal}} in this work is to 
(1) identify the microarchitectural bottlenecks of agentic coding workloads on real high-performance CPUs, 
(2) understand how these bottlenecks differ from those of the benchmarks 
that architects traditionally use to design CPUs (e.g., SPEC CPU 2026~\cite{spec2026}), 
and (3) derive implications \approved{for the design of future CPUs}.}

%% file: src/04related_work.tex
\section{Key Related Works} \label{sec:related_work}
\approved{%
Several recent works characterize \approved{the execution of agents}~\cite{raj2026understandinganalyzingoptimizingagentic, yuan2026agentic, yang2026architectural, chang2026llm, omri2026agent, lu2026agentic, park2026system}.
\approved{These works study either the microarchitectural behavior of an agent on a CPU~\cite{yang2026architectural}
or its system-level behavior: the E2E latency breakdown~\cite{raj2026understandinganalyzingoptimizingagentic, yuan2026agentic}, the serving systems~\cite{chang2026llm},
\approved{the memory of an agent across a long task}~\cite{omri2026agent}, the placement of tools on CPUs and GPUs~\cite{lu2026agentic}, and the cost of harnesses~\cite{park2026system}.}}

\approved{%
These works fall short in two key ways.
First, \approved{all of these works except one~\cite{yang2026architectural}} focus on system-level analysis
rather than microarchitectural bottleneck analysis.
Yang et al.~\cite{yang2026architectural} provide a microarchitectural analysis
but do \emph{not} show how the bottlenecks of \approved{an agent} differ from those of the benchmarks
that architects traditionally use to design CPUs (e.g., SPEC CPU 2026~\cite{spec2026}).
Second, most of these works evaluate simplified agents \approved{with} minimal harnesses (e.g., Mini-SWE-Agent~\cite{raj2026understandinganalyzingoptimizingagentic})
or small self-hosted LLMs (e.g., GPT-OSS-20B~\cite{raj2026understandinganalyzingoptimizingagentic}).
In contrast, we characterize the agents that developers typically use~\cite{stackoverflow2026survey, robbes2026agenticmuch},
which pair production-grade harnesses (e.g., OpenCode~\cite{opencode}) with frontier LLMs (e.g., Opus 5~\approved{\cite{anthropic2026opus5}}).
As \approved{the} harness determines the CPU work that surrounds each LLM call, and the LLM determines the sequence of tool calls,
both the harness and the LLM choices change the microarchitectural bottlenecks of an agentic coding workload, as we show later
(\Cref{sec:uarch_analysis,sec:proc_analysis})}.

%% file: src/06challenges.tex
\section{Key Challenges} \label{sec:challenges}

\approved{%
Profiling agents that pair production-grade harnesses with frontier LLMs, however, poses two key challenges.}
\approved{%
First, an agentic coding workload is inherently nondeterministic. 
More specifically, two runs of the same task may \approved{receive different LLM responses at different latencies,} 
and thus may execute different sequences of LLM calls and tool calls. 
\approved{Each of these differences can change the microarchitectural profile.} 
Some harnesses (e.g., SWE-Agent~\cite{yang2024sweagent}) can record and replay the LLM responses of a run, 
but this mechanism is neither available in every harness nor equivalent across harnesses.}
\approved{%
Second, to gain visibility into the execution of an agent, 
profiling should separate the CPU work of the harness from \approved{that} of the tools. 
This separation shows whether the harness and the tools have different microarchitectural bottlenecks. 
Because each harness \approved{executes} its tools differently 
(e.g., SWE-Agent \approved{runs} every tool call in a separate task container, 
whereas OpenCode~\cite{opencode} \approved{runs} several tools inside its own process), 
no existing method separates the two across different harnesses.}

%% file: src/07sisyphus.tex
\section{Sisyphus} \label{sec:sisyphus}

\approved{%
To overcome the two key challenges (\Cref{sec:challenges}), we develop \textbf{\emph{Sisyphus}}, 
an infrastructure that replays agentic coding workloads for microarchitectural profiling on real CPUs.
\approved{It} overcomes the first challenge by recording a run of an agent once and replaying it with its recorded LLM responses and latencies,
and the second by measuring the CPU work of the harness and that of the tools separately.}

\begin{figure}[!h] 
\figtop
\centering
\includegraphics[width=\columnwidth]{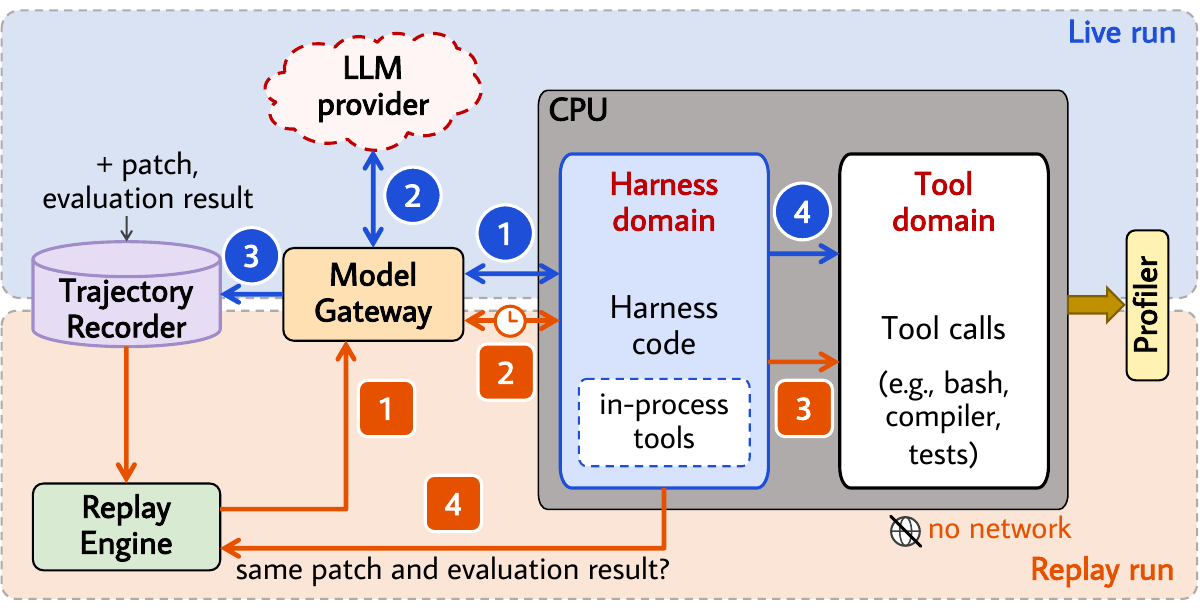}
\figcap
\caption{\approved{%
Overview of Sisyphus.
}}
\figbot
\label{fig:architecture}
\end{figure}

\approved{%
\Cref{fig:architecture} shows an overview of Sisyphus.
Sisyphus profiles an agentic coding workload in two phases.
First, during a \emph{live run} with a real LLM provider, Sisyphus records the \emph{trajectory} of an agent,
i.e., the sequence of LLM calls and tool calls that the agent executes to solve a task,
including every LLM response and its latency.
Second, during a \emph{replay run}, Sisyphus re-executes the recorded trajectory \emph{without} the LLM provider:
  it returns each recorded LLM response after its recorded latency,
and the harness re-executes every tool call on the CPU.
Sisyphus consists of four components\approved{.}
The \emph{Model Gateway} receives every LLM call of the agent:
it forwards the call to the LLM provider during a live run
and returns the recorded LLM response during a replay run.
The \emph{Trajectory Recorder} stores the trajectory of a live run.
The \emph{Replay Engine} loads a stored trajectory into the Model Gateway and checks the outcome of a replay run.
The \emph{Profiler} measures the CPU work of \approved{the agent} with hardware performance counters in both phases.
We describe the live run in \Cref{sec:sisyphus-live}, the replay run in \Cref{sec:sisyphus-replay},
and how Sisyphus separates the CPU work of the harness from that of the tools in \Cref{sec:sisyphus-domains}.}

\subsection{\approved{Recording a Live Run}} \label{sec:sisyphus-live}

\approved{%
The key idea of a live run is to record the agent at the boundary of LLM calls.
Every tool call that an agent executes comes from an LLM response.
Therefore, by recording every LLM response and its latency,
Sisyphus records every action that the agent takes,
independently of how the harness executes its tool calls.}

\approved{%
The blue circles in \Cref{fig:architecture} mark the four steps of a live run.
The harness sends an LLM call to the Model Gateway (\bluecircled{1}).
The Model Gateway forwards the LLM call to the LLM provider
and returns the complete LLM response to the harness (\bluecircled{2}).
The Trajectory Recorder stores the LLM call, its LLM response, and its latency,
i.e., the time from the LLM call to the complete LLM response (\bluecircled{3}).
The harness executes the tool calls of the response on the CPU (\bluecircled{4})
and then sends the next LLM call.
When the agent stops, Sisyphus evaluates \approved{its final code patch}
with the official tests of the task, \emph{without} network access.
\approved{It} stores this patch and the evaluation result
(i.e., whether the patch solves the task) with the trajectory.}

\approved{%
Sisyphus stores every record of a live run with a checksum
and discards a live run whose records are incomplete or inconsistent.
During a live run, the Profiler measures the CPU work of the agent
with one group of hardware performance counters \approved{(e.g., instructions, cycles, and the Top-Down events~\cite{yasin_ispass2014}) in 100~ms windows.}
\approved{We validate the replay runs against this measurement} (\Cref{sec:validation}).}

\approved{%
In Sisyphus, \approved{recording the live runs of a harness} requires little harness-specific code.
For example, for OpenCode, the Model Gateway is a proxy that OpenCode reaches through its configurable LLM endpoint,
so OpenCode runs \emph{without} any change to its code.
For SWE-Agent, a \approved{source change of fewer than 100 lines} routes every LLM call into the Model Gateway,
which runs inside the SWE-Agent process.
The rest of Sisyphus is shared across harnesses:
only about 2.5\% of the code of Sisyphus is specific to OpenCode.}

\subsection{\approved{Replaying a Trajectory}} \label{sec:sisyphus-replay}

\approved{%
The key idea of a replay run is to replace the LLM provider with the recorded trajectory,
while the CPU executes the harness and every tool call.
\approved{Every replay run in this paper keeps the recorded latency of every LLM call:
Sisyphus returns each recorded LLM response only after its recorded latency elapses.}\footnote{\approved{Sisyphus also offers a replay mode that returns each LLM response \emph{without} waiting, for studies that ignore the effect of the LLM response latency on the microarchitectural state of the CPU. We do not use this mode in this paper.}}
While the agent waits for an LLM response, the CPU idles\approved{.}
\approved{This idle time changes the microarchitectural state (e.g., the contents of the caches) that the next tool call starts with.}}

\approved{%
The orange squares in \Cref{fig:architecture} mark the four steps of a replay run.
The Replay Engine reads the trajectory and loads the recorded LLM responses and their latencies into the Model Gateway (\orangesquared{1}).
The harness sends each LLM call to the Model Gateway,
which returns the next recorded LLM response once the recorded latency of that LLM call \approved{elapses after} the call \approved{arrives} (\orangesquared{2}).
The harness executes the tool calls of the response on the CPU (\orangesquared{3}), as in the live run.
When the agent stops, Sisyphus evaluates the final code patch with the official tests of the task\approved{.}
\approved{The} Replay Engine accepts the replay run only if its patch and its evaluation result equal those of the live run (\orangesquared{4}).
We call this check the \emph{validity check}.}

\approved{%
\approved{A run of an agent has four key sources of nondeterminism: the LLM responses, the LLM response latencies, network accesses, and tool execution timing.
A replay run removes the first three.}
First, the Model Gateway returns the recorded LLM responses in their recorded order,
regardless of the content of each LLM call.
Second, the Model Gateway reproduces the recorded LLM response latencies.
Third, every replay run executes in fresh containers \emph{without} network access:
local copies of the dependencies that the live run \approved{downloads} (e.g., software packages) replace these downloads,
and every other network access fails.
Sisyphus does \emph{not} control the fourth source, tool execution timing
(e.g., a Java test that times out in only some runs because of garbage-collection pauses).
\approved{Instead, we discard every replay run whose patch differs from that of its live run.}\footnote{\approved{Of the 749 replay runs of our study (seven per trajectory on the x86 machine, each with a different group of performance counters; one of the 108 live runs does not complete),
729 (97.3\%) produce the same patch as their live run, and 720 (96.1\%) also pass the validity check (\orangesquared{4}). 
Unless stated otherwise, all x86 results in \Cref{sec:analysis}
use these 729 runs.}} %
}

\approved{%
Sisyphus repeats the replay run of a trajectory once per group of hardware performance counters
(\approved{seven groups on the x86 machine and eight on the ARM machine}),
so that the Profiler measures every group \emph{without} multiplexing
(i.e., time-sharing the counters among more events than the CPU can count at once).
Before each replay run, Sisyphus resets the containers and the code repository of the task
to their state at the start of the live run.}

\subsection{\approved{Separating the Harness from the Tools}} \label{sec:sisyphus-domains}

\approved{%
Sisyphus attributes the CPU work of an agent to two \emph{execution domains}.
The \emph{harness domain} contains the harness process.
The \emph{tool domain} contains every process that a tool call creates (e.g., a shell, a compiler, or a test suite).
Sisyphus implements each execution domain as a Linux control group (cgroup),
so that the Profiler can measure each execution domain separately.}

\approved{%
The content of each execution domain depends on how the harness executes its tool calls.
SWE-Agent \approved{runs} every tool call in a separate task container,
so its tool domain contains all of \approved{the CPU work of its tools}.
OpenCode \approved{runs} some tool calls (e.g., reading or editing a file) inside its own process.
The CPU work of these \emph{in-process tools} belongs to the harness domain,
and the tool domain of OpenCode contains the shell commands that OpenCode starts and their descendants.}

\approved{%
One replay run of each trajectory measures the two execution domains separately
(i.e., the instructions, cycles, and CPU time of each domain; \Cref{sec:harness-tool}).
Every other replay run measures the two execution domains together \approved{(i.e., the whole CPU work of the agent)} %
because the CPU cannot count the Top-Down events~\cite{yasin_ispass2014} of several cgroups at the same time.}

\subsection{\approved{Validation}} \label{sec:validation}

\approved{%
In this section, we validate two properties of Sisyphus.
First, Sisyphus provides \emph{reproducible} executions,
i.e., a replay run reproduces the microarchitectural profile of its live run.
Second, Sisyphus provides \emph{repeatable} executions,
i.e., two replay runs of the same trajectory show the same microarchitectural profile.
We validate both properties on the x86 machine, for all 36 tasks and the three agents considered in this study (\Cref{sec:profiling-methodology}):
SWEA\,+\,GLM, OC\,+\,GLM, and OC\,+\,Opus (OpenCode with Opus~5).
For each of the 108 trajectories (i.e., 36 tasks $\times$ 3 agents),
we compare its live run with two replay runs, Replay~1 (R1) and Replay~2 (R2).
We use every trajectory whose replay runs pass the validity check (\Cref{sec:sisyphus-replay}):
106 trajectories for R1, and 103 for both R1 and R2.}

\approved{%
We compare the microarchitectural profiles of two runs with two metrics, over the active windows of each run
(i.e., the 100~ms windows that retire at least one million instructions; see~\Cref{sec:profiling-methodology}).
First, the \emph{end-to-end IPC} of a run is its instructions per cycle (IPC) over all its active windows,
i.e., all their instructions divided by all their cycles.
Second, the Top-Down level-1 breakdown~\cite{yasin_ispass2014} is the share of the Top-Down slots in each of four categories:
Retiring, Frontend-bound, Bad speculation, and Backend-bound (\Cref{sec:profiling-methodology}).
Two runs \emph{agree} on the end-to-end IPC when their end-to-end IPCs differ by at most 3\%,
and on a category when their shares of that category differ by at most 3 percentage points (pp).}

\begin{figure*}[htbp]
\centering
\includegraphics[width=\textwidth]{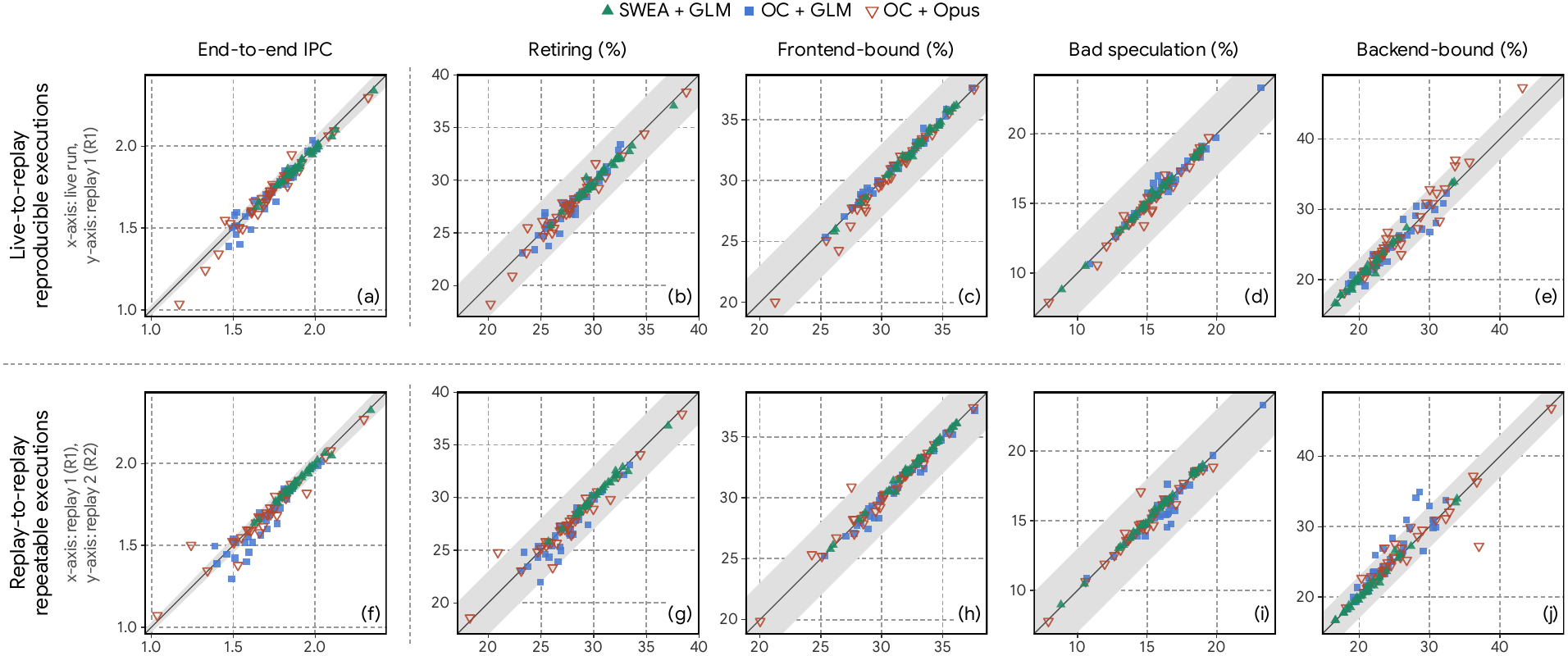} %
\caption{\approved{%
Validation of Sisyphus on the x86 machine, for all 36 tasks and the three agents.
Each point is one trajectory whose replay runs pass the validity check (106 in the top row, 103 in the bottom row).
Top row (reproducible executions): Replay~1 (R1, y-axis) against its live run (x-axis).
Bottom row (repeatable executions): Replay~2 (R2, y-axis) against R1 (x-axis).
Columns: end-to-end IPC and the share (\%) of each Top-Down level-1 category.
The gray area marks where two runs \emph{agree}: within $\pm$3\% (IPC) and $\pm$3 percentage points (category shares) of the diagonal.}}
\label{fig:validation}
\end{figure*}

\approved{%
\Cref{fig:validation} shows both validations, with one point per trajectory.
The top row (\Cref{fig:validation}(a)--(e)) validates reproducible executions: it plots R1 (y-axis) against its live run (x-axis).
The bottom row (\Cref{fig:validation}(f)--(j)) validates repeatable executions: it plots R2 (y-axis) against R1 (x-axis).
A point on the diagonal marks two runs with the same value.
The gray area around the diagonal marks where two runs agree.}

\approved{%
\paraheading{Reproducible.}
We draw three key takeaways from \Cref{fig:validation}(a)--(e).
First, R1 agrees with its live run on the end-to-end IPC in 87 of the 106 trajectories (82.1\%),
with a median absolute difference of 1.0\%.
It agrees in all 35 SWEA\,+\,GLM, 26 of 36 OC\,+\,GLM (72.2\%), and 26 of 35 OC\,+\,Opus trajectories (74.3\%).
Second, trajectories that disagree on the end-to-end IPC differ more in instruction count:
the instruction counts of R1 and its live run differ by a median of 7.7\% in the 19 trajectories that disagree,
against 2.3\% in the 87 trajectories that agree.
R1 executes fewer instructions than its live run in 104 of the 106 trajectories.
Third, R1 agrees with its live run on every category in 102 of the 106 trajectories (96.2\%).
Each of the other four trajectories disagrees only on Backend-bound, by at most 4.1~pp.} %

\approved{%
\paraheading{Repeatable.}
We draw three key takeaways from \Cref{fig:validation}(f)--(j).
First, R2 agrees with R1 on the end-to-end IPC in 84 of the 103 trajectories (81.6\%),
with a median absolute difference of 0.6\%.
It agrees in all 34 SWEA\,+\,GLM, 23 of 35 OC\,+\,GLM (65.7\%), and 27 of 34 OC\,+\,Opus trajectories (79.4\%).
Second, trajectories that disagree on the end-to-end IPC differ in cycle count, not in instruction count:
the cycle counts of R1 and R2 differ by a median of 7.0\% in the 19 trajectories that disagree,
against 0.6\% in the 84 trajectories that agree.
Their instruction counts differ by a median of only 1.2\% and 0.3\%.
Third, R2 agrees with R1 on every category in 95 of the 103 trajectories (92.2\%).
Each of the other eight trajectories disagrees on Backend-bound, by at most 9.8~pp.} %

\approved{%
We conclude that Sisyphus provides reproducible and repeatable executions of agentic coding workloads across different harnesses,
thus enabling stable microarchitectural profiles of these workloads.}

%% file: src/08methodology.tex
\section{Profiling Methodology} \label{sec:profiling-methodology}

\approved{%
Using Sisyphus, we perform a large-scale microarchitectural characterization study
across 36 tasks, two harnesses, two LLMs, and two types of high-performance CPUs (x86 and ARM).}

\approved{%
\begin{sloppypar}%
\paraheading{Agents.} \label{sec:agent-config}
We study three agents that combine two harnesses with two LLMs\approved{:} 
SWE-Agent~1.1.0~\cite{yang2024sweagent} (SWEA) with GLM~5.2~\cite{glm5team2026,zai2026glm52} (GLM), 
OpenCode~1.18.18~\cite{opencode} (OC) with GLM~5.2, 
and OpenCode with Opus~5~\cite{anthropic2026opus5} (Opus).
We call these agents SWEA\,+\,GLM, OC\,+\,GLM, and OC\,+\,Opus. 
Each agent reaches its LLM through OpenRouter~\cite{openrouter2026web} with a sampling temperature of 0.6\approved{.} 
We record one live run per task and agent.
\end{sloppypar}}

\approved{%
\paraheading{Agentic coding tasks.} \label{sec:workloads}
\approved{We select 36 of the 300 tasks of SWE-bench Multilingual~\cite{swebenchmultilingual} in two steps.
First, we execute every task once with SWEA\,+\,GLM and classify it into one of four \emph{task classes}
(build, test, search, or mixed) by the commands that its tool calls execute (e.g., a compiler, a test runner, or \texttt{grep}).
A task belongs to the class of its most common kind of command if it leads the next kind by at least 10~pp;
otherwise, the task is classified as mixed. 
Second, for each of the nine programming languages, we pick the task of each class
whose CPU time in the tool domain is closest to the class median, yielding $9\times4=36$ tasks.
When a language has no suitable task of a class, we pick another task of its most common class.}}

\approved{%
\paraheading{Reference benchmarks.}
\approved{We} compare the agentic coding workloads against two \approved{types} of benchmarks 
that architects traditionally use to design CPUs. 
The \emph{SPEC26} workloads are 26 SPEC CPU 2026 benchmarks~\cite{spec2026} 
\approved{(14 integer and 12 floating-point rate benchmarks)}, each running one copy with its reference input. 
The \emph{Server} workloads are ten \approved{benchmarks} from DCPerf~\cite{dcperf}, Renaissance~\cite{renaissance}, and DaCapo~\cite{dacapo}.\footnote{\approved{DCPerf: feedsim and video transcoding; Renaissance: finagle-http, finagle-chirper, page-rank, naive-bayes, and neo4j-analytics; DaCapo: cassandra, kafka, and tomcat.}} 
Six of them run on production-scale datasets instead of their bundled inputs (e.g., a 21\,GB Cassandra database).}

\approved{%
\paraheading{Machines.}
We profile two machines with different instruction set architectures (ISAs): 
\approved{the \emph{x86 machine} (Intel Xeon w5-3425) and the \emph{ARM machine} (AWS Graviton~5)} (\Cref{tab:machines}). 
On each machine, the agent executes on eight \emph{measured} cores, 
and the operating system, its interrupts, and its unbound kernel \approved{threads} execute on separate \emph{housekeeping} cores. 
We fix the core frequency (3.2\approved{\,}GHz on x86 and 3.3\approved{\,}GHz on ARM), 
disable transparent huge pages \approved{to remove page compaction as a source of variation between runs},
and disable simultaneous multithreading (SMT) on the \approved{x86 machine}, except in our SMT study (\Cref{sec:smt}).}

\begin{table}[htbp]

\centering
\caption{\approved{Specifications of \approved{the two machines} (BTB: branch target buffer; \approved{L1I/L1D: L1 instruction/data cache;} iTLB/dTLB: instruction/data \approved{translation lookaside buffer (TLB)}).}}
\label{tab:machines}
\footnotesize
\setlength{\tabcolsep}{3pt}
\begin{tabular}{>{\bfseries\raggedright\arraybackslash}p{0.55in}|| >{\raggedright\arraybackslash}p{1.22in}| >{\raggedright\arraybackslash}p{1.22in}}
\hline
 & x86 & ARM \\
\hline\hline
Processor & Intel Xeon w5-3425 (Sapphire Rapids)~\cite{intel_opt,spr_cnc}; 12 cores (8 measured); 2-way SMT; 3.2\,GHz; 6 Top-Down slots/cycle 
 & AWS Graviton~5 (Neoverse-V3)~\cite{graviton_guide,neoversev3_jia}; 192 cores (8 measured); no SMT; 3.3\,GHz; 10 Top-Down slots/cycle \\
\hline
Frontend structures & \approved{12\,K}-entry BTB~\cite{hwcooling_gc}; \approved{4\,K}-entry micro-op cache 
 & \approved{1\,K}-entry nano BTB + \approved{12\,K}-entry 2-level main BTB~\cite{neoversev3_jia,bruce2023arm}; no micro-op cache \\
\hline
Caches & L1I: 32\,KB, 8-way; L1D: 48\,KB, 12-way; L2: 2\,MB/core, 16-way; L3: 30\,MB shared, 15-way 
 & L1I: 64\,KB, 4-way; L1D: 64\,KB, 4-way; L2: 2\,MB/core, 8-way; L3: 192\,MB shared \approved{(2$\times$96\,MB)} \\
\hline
TLBs & L1 iTLB: 256 entries (4\,KB) + 32 (2/4\,MB); L1 dTLB: 96 entries (4\,KB, loads); L2 TLB: 2,048 entries, shared 
 & L1 iTLB: 48 entries; L1 dTLB: 96 entries \approved{(both fully associative)}; L2 TLB: 2,048 entries, 8-way, shared \\
\hline
Memory & 64\,GB DDR5-4800, 8 channels & 377\,GB DDR5-8800, 12 channels \\
\hline
OS & Ubuntu 24.04, Linux 6.17 & Ubuntu 24.04, Linux 6.17 \\
\hline
\end{tabular}
\end{table}

\approved{%
\paraheading{Measurement.}
Each replay run measures one group of hardware performance counters 
with Linux \texttt{perf}~\cite{perf} in 100~ms windows, 
counting only the CPU work of the agent (\Cref{sec:sisyphus-domains}) on the measured cores. 
\approved{We run every replay run} at the fixed frequency without thermal throttling. 
Top-Down analysis~\cite{yasin_ispass2014} divides each cycle into \emph{Top-Down slots}, \approved{each of which can hold one micro-op}
(6 per cycle on x86 and 10 on ARM).
Unless stated otherwise, we report every metric over the \emph{active} windows 
\approved{(i.e., the windows that retire at least one million instructions),} 
which excludes idle windows (e.g., while the agent waits for an LLM response).}

\approved{%
\paraheading{Metrics.}
\approved{We report the \emph{end-to-end IPC} of each run, i.e., all instructions of its active windows divided by all their cycles (\Cref{sec:validation}).} 
The \emph{Top-Down level-1 breakdown} divides the Top-Down slots into four \emph{categories}:
Retiring (slots that retire a micro-op), Frontend-bound (slots that the frontend leaves empty),
Bad speculation (slots that mis-speculation wastes), and Backend-bound (slots that \approved{the backend cannot accept}).
We report the \emph{share} of each category \approved{(i.e., the fraction of the Top-Down slots in the category)},
weighted by the slots of each window. 
We report the misses per \approved{kilo-instruction} (MPKI) of the branch predictor, the BTB, the caches, and the TLBs.
\approved{We report medians over the tasks of an agent, except for Top-Down shares, which are means.}}

%% file: src/11a_uarch_analysis.tex
\section{\approved{Profiling Results}} \label{sec:analysis}
\approved{We analyze \workloads at three levels: the microarchitecture (\Cref{sec:uarch_analysis}), the processes (\Cref{sec:proc_analysis}), and the ISA (\Cref{sec:isa_analysis}). \Cref{sec:implications} derives the implications for future CPUs.}

\subsection{Microarchitecture-Level Analysis} \label{sec:uarch_analysis}

\subsubsection{\approved{Top-Down Overview}} \label{sec:tma_l1}

\begin{figure}[htbp]
\figtop
\centering
\includegraphics[width=\columnwidth]{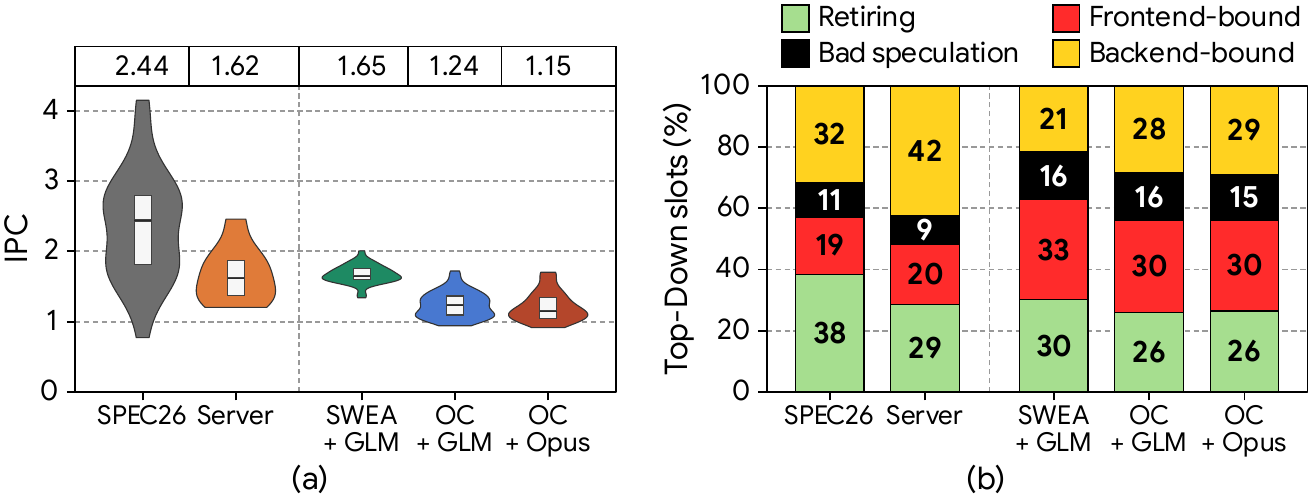}
\figcap
\caption{
\approved{(a) IPC distribution 
and (b) mean share of each \approved{Top-Down level-1 category}, on the x86 machine.}
}
\figbot
\label{fig:ipc_tma}
\end{figure}

\approved{%
To find the \approved{bottlenecks} of \workloads, we study their IPC and their Top-Down level-1 breakdown (\Cref{sec:profiling-methodology}).
\Cref{fig:ipc_tma} shows (a) the IPC distribution as violin plots\footnote{\approved{A violin spans the minimum to the maximum over its workloads, and its width shows their density. Its box spans the first to the third quartile, and its line marks the median.}} and (b) the mean share of each category
for the \workloads of each \agent and for the SPEC26 and Server workloads.
We make three key observations \approved{from \Cref{fig:ipc_tma}}.
}

\observation{\label{obs:ipc-low}
    \approved{\approved{Agentic coding workloads} of every \agent have a lower median IPC than the SPEC26 workloads,
    and those of OC\,+\,GLM and OC\,+\,Opus have a lower median IPC than the Server workloads.}
}

\approved{%
The median IPC of \workloads is 1.5--2.1$\times$ \approved{below} that of the SPEC26 workloads\approved{;}
\approved{that} of OC\,+\,GLM and OC\,+\,Opus is 23.4\% and 28.8\% \approved{below} that of the Server workloads, respectively.
}

\observation{\label{obs:tma-frontend}
    \approved{Agentic coding workloads spend 1.5--1.7$\times$ more of their Top-Down slots in the Frontend-bound and Bad speculation categories
    than the SPEC26 and Server workloads.}
}

\approved{%
Frontend-bound and Bad speculation together take 48.3\%, 45.7\%, and 44.5\% of the Top-Down slots %
of SWEA\,+\,GLM, OC\,+\,GLM, and OC\,+\,Opus,
against 29.9\% for the SPEC26 workloads and 29.0\% for the Server workloads (\Cref{fig:ipc_tma}(b)).
\approved{Frontend-bound is the largest category of the \workloads of every \agent (29.7--32.7\%), larger than Retiring.}
\approved{The Top-Down level-2 breakdown (not shown) attributes 67.3--85.0\% of the Frontend-bound excess of \workloads over the SPEC26 workloads to fetch latency, not to fetch bandwidth.}
\approved{Instruction cache misses cause only 35.6--37.4\% of their fetch latency; the rest includes the redirects of mispredicted branches and of BTB misses.}
The Frontend-bound share is \approved{near} or above the top of the range (15--30\%) that Kanev et al.~\cite{warehouse} report for the datacenter workloads of Google.
In contrast, Backend-bound is the largest \approved{category other than Retiring for the SPEC26 workloads (31.6\%), and the largest category for the Server workloads (42.4\%).}
\Cref{sec:branch} analyzes the frontend bottlenecks in detail.
} 

\observation{\label{obs:tma-model}
    \approved{Both the harness and the LLM change the microarchitectural bottlenecks of an \workload:
    the harness changes the Backend-bound share of most tasks,
    and the LLM changes it for nearly a third of the tasks (not shown here).}
}

\approved{%
\begin{sloppypar}
As \Cref{fig:ipc_tma}(b) shows, \approved{from SWEA\,+\,GLM to OC\,+\,GLM}, which use the same LLM, %
the mean Backend-bound share rises from 21.6\% to 28.3\%\approved{.}
\approved{The} Backend-bound share changes by more than 5\approved{~pp} in \approved{most tasks},
with a median change of +6.5~pp.
Although \approved{the mean share of} every category in the Top-Down \approved{level-1} breakdown stays nearly \approved{the} same
between OC\,+\,GLM and OC\,+\,Opus (which use the same harness),
the Backend-bound share changes by more than 5~pp in \approved{nearly a third of the tasks} (not shown here).
This change matches how the CPU work of a task splits between the harness domain and the tool domain (\Cref{sec:sisyphus-domains}):
the Backend-bound share of a task decreases as the share of its CPU work in the tool domain
(i.e., its \emph{tool share}) increases.
\approved{From OC\,+\,GLM to OC\,+\,Opus, the tool share of \texttt{php-cs-fixer-8064} rises from 18.8\% to 93.6\%,}
\approved{and its Backend-bound share falls by 10.0~pp.}
\end{sloppypar}
}

\approved{%
We conclude that (1) \workloads \approved{spend 1.5--1.7$\times$ more of their Top-Down slots} in the Frontend-bound and Bad speculation categories
than the SPEC26 and Server workloads,
and (2) both the harness and the LLM \approved{change the microarchitectural bottlenecks of an \workload}.}

\subsubsection{\approved{Frontend Analysis}} \label{sec:branch}

\begin{figure}[htbp]
\figtop
\centering
\includegraphics[width=\columnwidth]{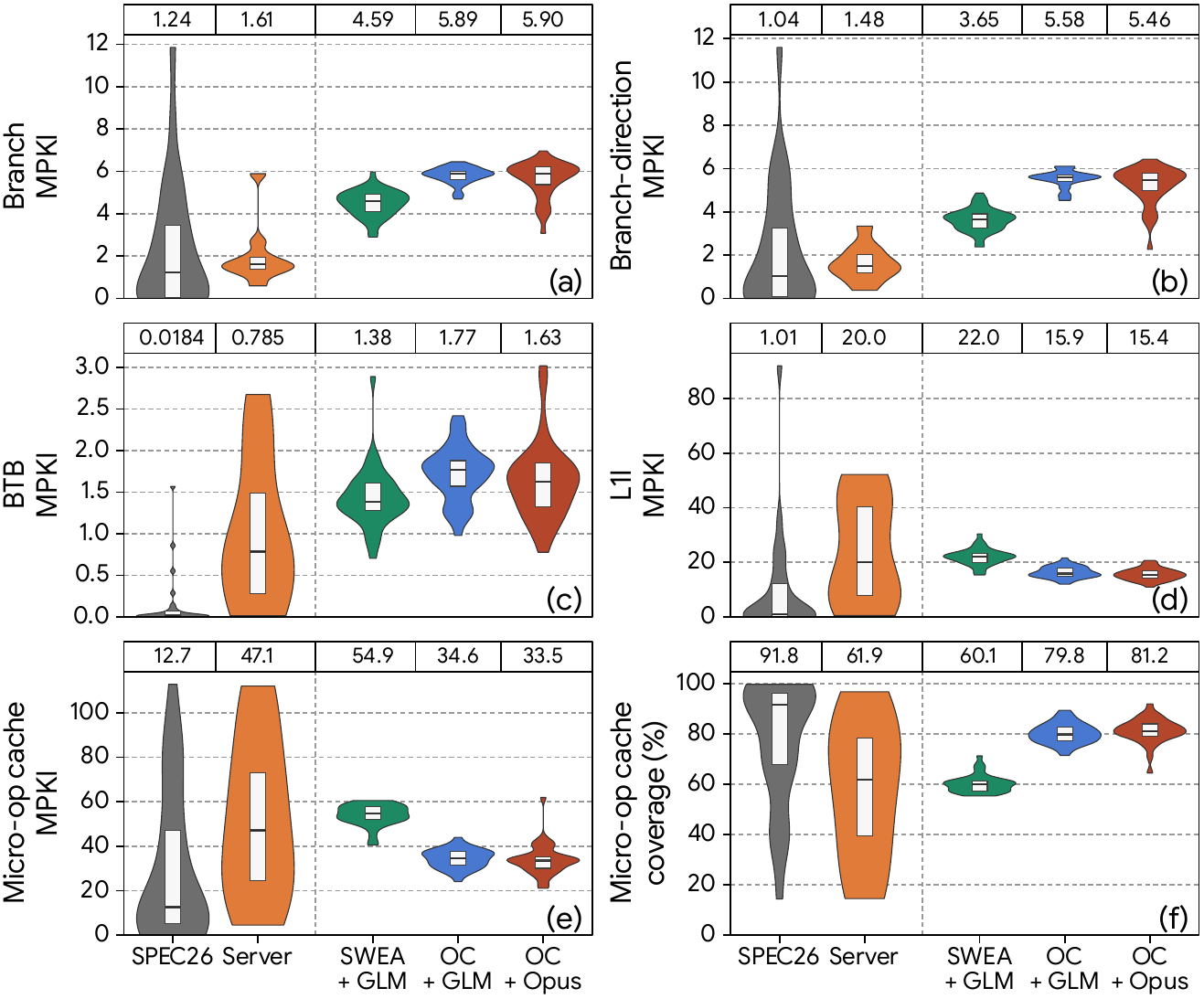}
\figcap
\caption{
\approved{Branch prediction and instruction supply on the x86 machine\approved{: (a) branch MPKI, (b) branch-direction MPKI, (c) BTB MPKI, (d) L1I MPKI, (e) micro-op cache MPKI, and (f) micro-op cache coverage}.
}
}
\figbot
\label{fig:branch}
\end{figure}

\approved{%
\begin{sloppypar}%
To find what causes the large Frontend-bound and Bad speculation shares of \workloads (\Cref{obs:tma-frontend}),
we study the structures that predict branches and supply instructions.
\Cref{fig:branch} shows six metrics of these structures:
(a) the mispredicted branches per kilo-instruction (branch MPKI),
(b) the mispredicted conditional branches per kilo-instruction (branch-direction MPKI),
(c) the frontend redirects per kilo-instruction caused by \approved{BTB misses} (BTB MPKI),
(d) the misses per kilo-instruction in the \approved{L1I} (L1I MPKI),
(e) the misses per kilo-instruction in the micro-op cache (micro-op cache MPKI), and
(f) the share of the micro-ops that the micro-op cache delivers (micro-op cache coverage).
We make three key observations from \Cref{fig:branch}.\end{sloppypar}}

\observation{\label{obs:branch-mpki}
    \approved{Agentic coding workloads mispredict branches 3.7--4.8$\times$ more often than the SPEC26 workloads
    and 2.8--3.7$\times$ more often than the Server workloads\approved{, in both the harness and the tools}.}
}

\approved{%
The median branch MPKI of SWEA\,+\,GLM, OC\,+\,GLM, and OC\,+\,Opus is 4.59, 5.89, and 5.90, %
against 1.24 for the SPEC26 workloads and 1.61 for the Server workloads (\Cref{fig:branch}(a)).
\approved{Conditional} branches account for 79.6--94.7\% of these mispredictions (\Cref{fig:branch}(b)).
\approved{The harness causes 15.3--40.4\% of the mispredicted taken branches of the median task, and the tools cause 44.3--72.9\% (not shown here).}}

\observation{\label{obs:btb}
    \approved{Agentic coding workloads miss the BTB 75.1--96.1$\times$ more often than the SPEC26 workloads
    and 1.8--2.3$\times$ more often than the Server workloads,
    but \approved{miss the L1I about as often as the latter}.}
}

\approved{%
The median BTB MPKI of \workloads is 1.38--1.77, %
against 0.0184 for the SPEC26 workloads and 0.785 for the Server workloads (\Cref{fig:branch}(c)).
Their median L1I MPKI (15.4--22.0) is 15.2--21.8$\times$ that of the SPEC26 workloads (1.01)
and 0.8--1.1$\times$ that of the Server workloads (20.0) (\Cref{fig:branch}(d)).
}

\observation{\label{obs:dsb}
    \approved{The harness \approved{dictates} the micro-op cache coverage:
    the coverage of SWEA\,+\,GLM is close to that of the Server workloads,
    whereas the coverage of OC\,+\,GLM and OC\,+\,Opus is closer to that of the SPEC26 workloads.}
}

\approved{%
\begin{sloppypar}
The micro-op cache delivers 60.1\% of the micro-ops of SWEA\,+\,GLM, %
against 61.9\% for the Server workloads (\Cref{fig:branch}(f)).
It delivers 79.8\% and 81.2\% of the micro-ops of OC\,+\,GLM and OC\,+\,Opus,
against 91.8\% for the SPEC26 workloads.
Between OC\,+\,GLM and OC\,+\,Opus, the median of every metric in \Cref{fig:branch} differs by at most 1.1~MPKI or 1.4~pp.
\end{sloppypar}
}

\begin{figure}[htbp]
\figtop
\centering
\includegraphics[width=\columnwidth]{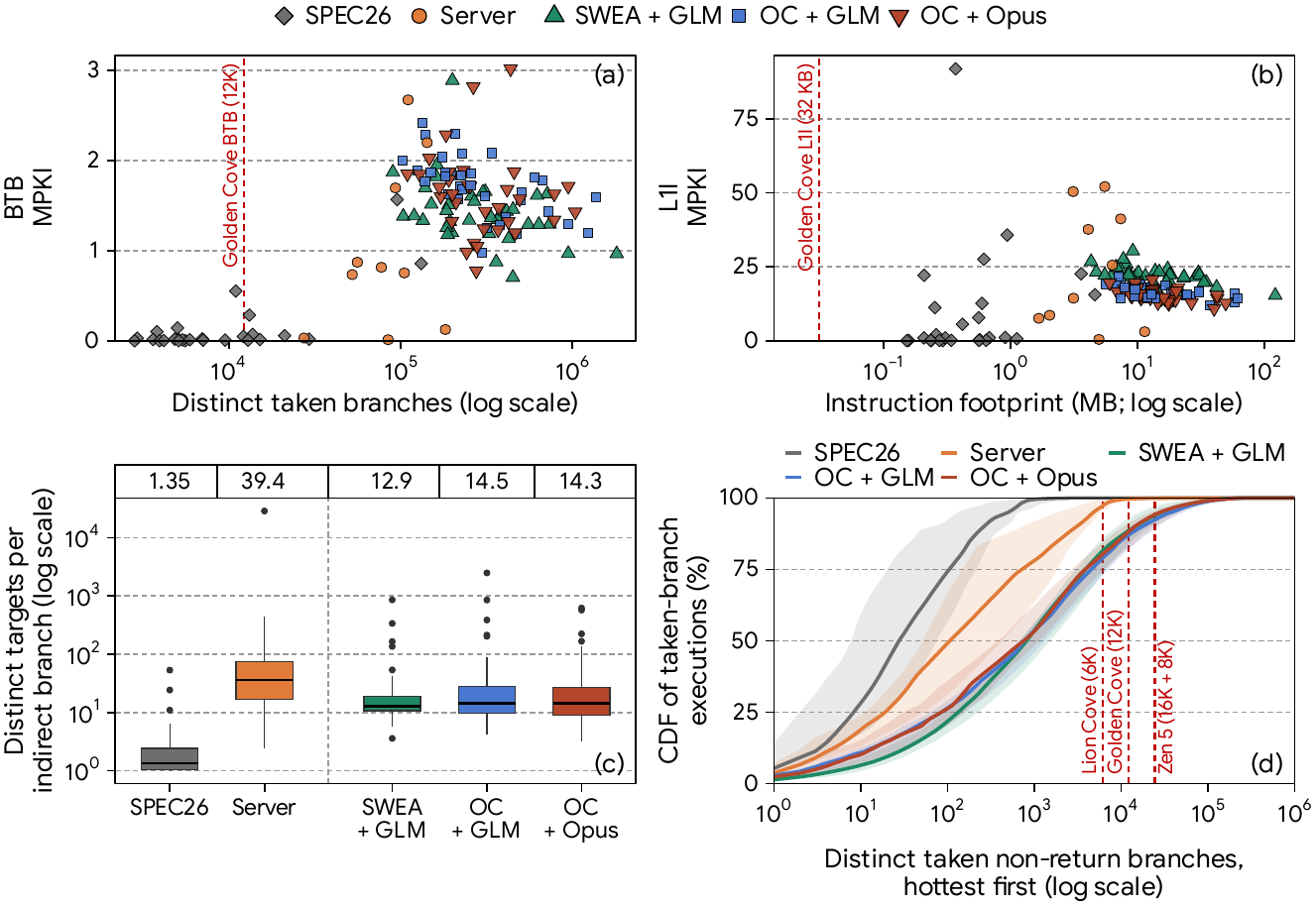}
\figcap
\caption{
\approved{Branch and code footprint on the x86 machine from LBR sampling:
(a) BTB MPKI against distinct taken branches,
(b) L1I MPKI against instruction footprint,
(c) distinct targets per indirect branch, and
(d) CDF of the distinct taken non-return branches, ranked by hotness.
The red lines mark the L1I size and the BTB entries of Golden Cove (our x86 machine), Lion Cove, and Zen~5~\cite{hwcooling_gc,lam2024lioncove,cohen2024zen5,cozma2024zen5bpu}.
}}
\figbot
\label{fig:branch_scatter}
\end{figure}

\approved{%
To find why \workloads miss the BTB and the L1I,
we sample the last branch record (LBR), a hardware buffer of the most recent taken branches of a core, in a separate replay run.
We identify a \emph{distinct taken branch} by its source address, as a BTB does.
\Cref{fig:branch_scatter} shows
(a) the BTB MPKI against the number of distinct taken branches,
(b) the L1I MPKI against the instruction footprint \approved{(i.e., the total size of the distinct 64\,B code lines that execute)},
(c) the number of distinct targets of an indirect branch,
and (d) the cumulative distribution function (CDF) of the distinct taken non-return branches, ranked by hotness.
Panel (d) excludes returns, because the return address stack, not the BTB, predicts their targets.
We make two key observations from \Cref{fig:branch_scatter}.}

\observation{\label{obs:btb-capacity}
    \approved{Agentic coding workloads execute 2.7--3.2$\times$ more distinct taken branches than the Server workloads,
    more than the BTB can hold.}
}

\approved{%
The median \workload executes 238.2\,K--285.9\,K distinct taken branches, %
against 6.5\,K for the SPEC26 workloads and 89.1\,K for the Server workloads (\Cref{fig:branch_scatter}(a)).
The BTB of our x86 machine has 12,288 entries (\Cref{tab:machines}).
Even if this BTB always held the hottest branches,
it would cover only 87.1--88.6\% of the \approved{non-return} taken branches of \workloads,
against 99.7\% for the Server workloads (\Cref{fig:branch_scatter}(d)).
\approved{This coverage bounds the footprint over the whole run, not the BTB miss rate, because the BTB refills as the core switches among processes.}
Covering 90\% of \approved{these taken branches needs the} 14.4\,K--17.4\,K hottest \approved{branches},
4.9--5.9$\times$ the entries that the Server workloads need\approved{.}
\approved{Even} the 24\,K entries of Zen~5 leave 5.8--7.6\% of \approved{these} taken branches uncovered.
}

\approved{%
Neither the harness nor the tools alone cause this pressure.
The 12,288-entry BTB covers 95.0--99.9\% of the taken branches of the harness alone
and 93.4--95.6\% of those of the tools alone, %
but only 87.1--88.6\% of all non-return taken branches of the workload, which also include the kernel.
The harness, the tools, and the kernel share one BTB,
\approved{and} the core switches among them 663--4,747 times per CPU-second (\Cref{sec:harness-tool}). %
Indirect branches add to this pressure:
an indirect branch of \workloads jumps to a median of 12.9--14.5 distinct targets,
against 1.35 for the SPEC26 workloads \approved{and 39.4 for the Server workloads} (\Cref{fig:branch_scatter}(c)).\footnote{LBR sampling records a subset of the taken branches,
so the number of distinct targets of a branch is a lower bound that grows with the number of samples.
\approved{The Server workloads have a median of 15.2--19.5$\times$ more LBR samples than \workloads, and the SPEC26 workloads 1.3--1.6$\times$ more.}
}}

\observation{\label{obs:branch-footprint}
    \approved{\approved{Agentic coding workloads have an instruction footprint} 411--433$\times$ \approved{the L1I size}
    and 2.8--3.0$\times$ that of the Server workloads.}
}

\approved{%
The median instruction footprint of \workloads is 13.5--14.2\,MB, %
against 0.41\,MB for the SPEC26 workloads and 4.8\,MB for the Server workloads (\Cref{fig:branch_scatter}(b)).
\approved{Their L1I MPKI is similar to that of the Server workloads} (\Cref{obs:btb}).}

\approved{%
We conclude that (1) \workloads stress three frontend structures (the conditional branch predictor, the BTB, and the L1I),
and (2) \approved{the BTB lacks the capacity for the branches that the harness, the tools, and the kernel execute together,}
\approved{and the L1I lacks the capacity for their instruction footprint}.}

\subsubsection{\approved{Memory Hierarchy Analysis}} \label{sec:memory}

\begin{figure}[htbp]
\figtop
\centering
\includegraphics[width=\columnwidth]{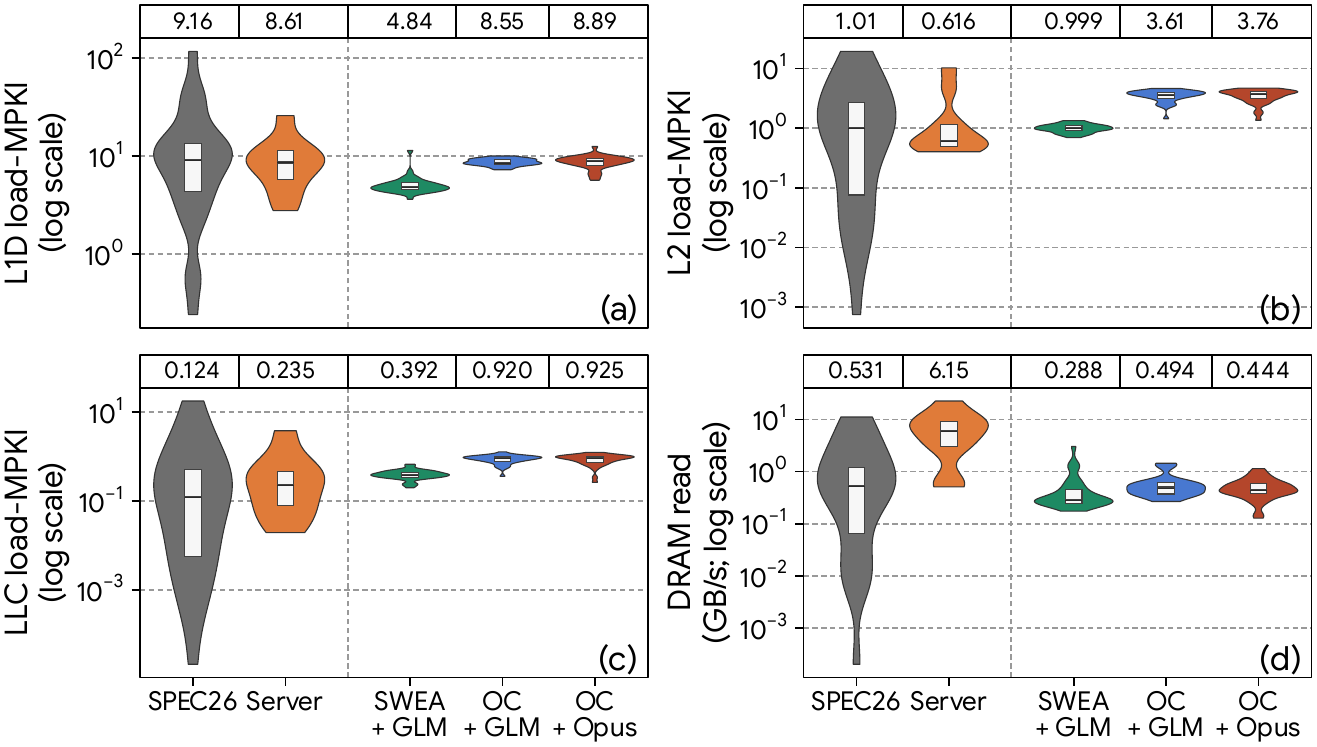}
\figcap
\caption{
\approved{\approved{Memory hierarchy} on the x86 machine\approved{: (a) L1D, (b) L2, and (c) LLC load-MPKI, and (d) DRAM read bandwidth}.
}
}
\figbot
\label{fig:memory}
\end{figure}

\begin{figure}[htbp]
\figtop
\centering
\includegraphics[width=\columnwidth]{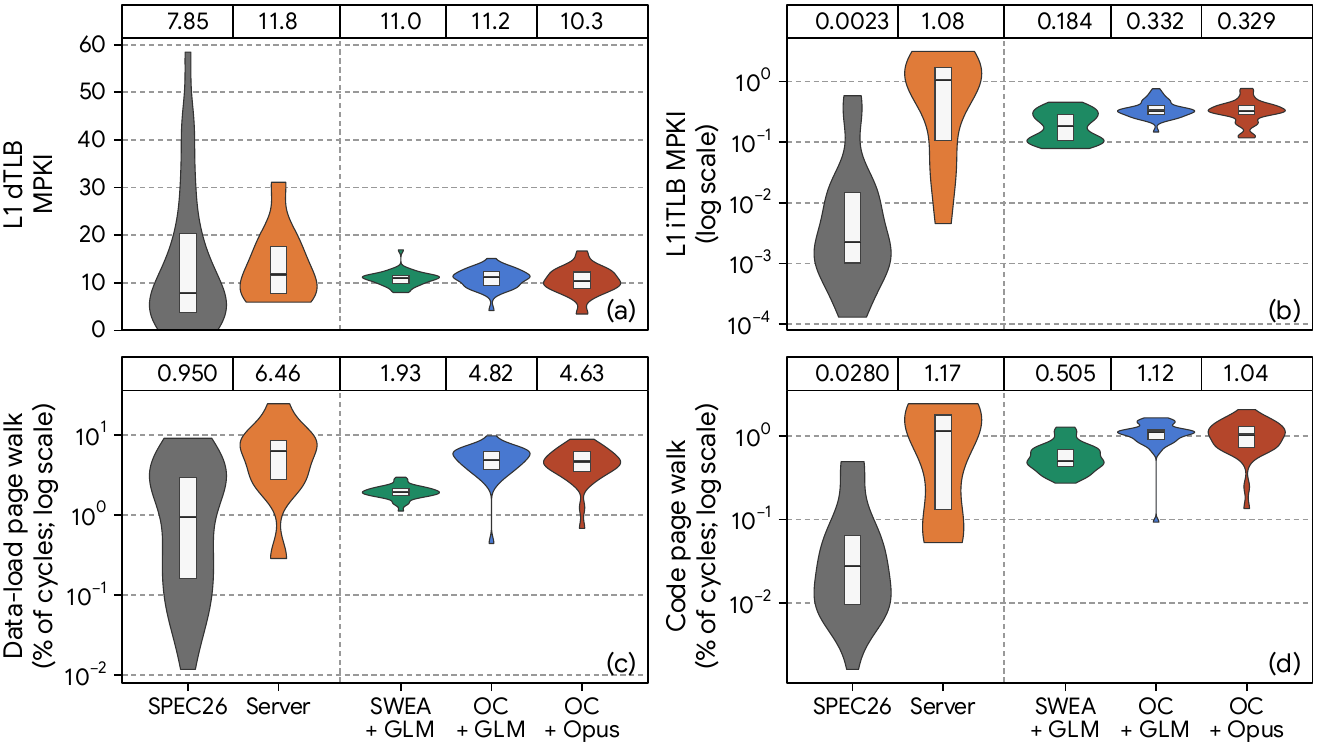}
\figcap
\caption{
\approved{Address translation on the x86 machine:
(a) dTLB MPKI, (b) iTLB MPKI, and the share of the cycles with (c) a data-load or (d) a code page walk in progress.
}
}
\figbot
\label{fig:tlb}
\end{figure}

\approved{%
To understand the Backend-bound share of \workloads \approved{(\Cref{fig:ipc_tma}(b))}
and why it changes with the harness (\Cref{obs:tma-model}),
we study \approved{the memory hierarchy}.
\Cref{fig:memory} shows
(a)--(c) the misses per kilo-instruction of data loads in the \approved{L1D} (L1D load-MPKI),
in the L2 cache (L2 load-MPKI), and in the last-level cache (LLC load-MPKI),
and (d) the DRAM read bandwidth.
We make three key observations \approved{from \approved{\Cref{fig:memory,fig:tlb}}}.}

\observation{\label{obs:cache-fit}
    \approved{The harness \approved{dictates} the \approved{L2 load-MPKI}:
    OC\,+\,GLM and OC\,+\,Opus miss the L2 3.6--3.7$\times$ more often than the SPEC26 workloads
    and 5.9--6.1$\times$ more often than the Server workloads,
    whereas SWEA\,+\,GLM \approved{matches} the SPEC26 workloads.}
}

\approved{%
The median L1D load-MPKI of \workloads (4.84--8.89) is close to or below %
that of the SPEC26 (9.16) and Server (8.61) workloads (\Cref{fig:memory}(a)).
The median L2 load-MPKI of OC\,+\,GLM and OC\,+\,Opus is 3.61 and 3.76,
against \approved{0.999 for SWEA\,+\,GLM,} 1.01 for the SPEC26 workloads, and 0.616 for the Server workloads (\Cref{fig:memory}(b)).
This difference is consistent with the larger Backend-bound share of OC\,+\,GLM over SWEA\,+\,GLM
(28.3\% against 21.6\%, \Cref{obs:tma-model}).}

\observation{\label{obs:dram-idle}
    \approved{Agentic coding workloads have a DRAM read bandwidth \approved{that is 0.5--0.9$\times$ that of} the SPEC26 workloads
    and 12.5--21.4$\times$ lower than that of the Server workloads.}
}

\approved{%
The median DRAM read bandwidth of \workloads is 0.288--0.494\,GB/s,
against 0.531\,GB/s for the SPEC26 workloads and 6.15\,GB/s for the Server workloads (\Cref{fig:memory}(d)).
\approved{Most of the gap to the Server workloads comes from parallelism: the Server workloads keep a median of \approved{6.3} CPUs busy, against \approved{0.5--0.7} for \workloads, and per busy CPU the gap shrinks to \approved{1.2--2.6$\times$}.}
However, their data loads miss the LLC more often per instruction than those of the \approved{SPEC26 and Server workloads}:
their median LLC load-MPKI is 0.392--0.925,
against 0.124 for the SPEC26 workloads and 0.235 for the Server workloads (\Cref{fig:memory}(c)).
}

\approved{%
\Cref{fig:tlb} shows address translation with 4\,KB pages:
(a) the misses per kilo-instruction in the \approved{L1 dTLB} (dTLB MPKI),
(b) the misses per kilo-instruction in the \approved{L1 iTLB} (iTLB MPKI),
and the share of the cycles in which the page walker translates an address (c) for a data load or (d) for a code fetch.}

\observation{\label{obs:tlb}
    \approved{\approved{A data page walk is in progress in 2.4--2.5$\times$ more cycles under OpenCode than under SWE-Agent.}
    Agentic coding workloads miss the iTLB 81.3--147.0$\times$ more often than the SPEC26 workloads \approved{and 3.2--5.9$\times$ less often than the Server workloads}.}
}

\approved{%
The median dTLB MPKI of \workloads (10.3--11.2) is close to that of the Server workloads (\approved{11.8})
and 1.3--1.4$\times$ that of the SPEC26 workloads (\approved{7.9}) (\Cref{fig:tlb}(a)).
A data page walk is in progress in 4.6--4.8\% of the cycles of OC\,+\,GLM and OC\,+\,Opus,
against 1.9\% for SWEA\,+\,GLM, 0.9\% for the SPEC26 workloads, and 6.5\% for the Server workloads (\Cref{fig:tlb}(c)).
The data loads of OpenCode miss the \approved{L2 TLB} more often:
they cause 0.35--0.40 data page walks per kilo-instruction, against 0.19 for SWE-Agent.
On the code side, the median iTLB MPKI of \workloads is 0.184--0.332,
against 0.00226 for the SPEC26 workloads and 1.08 for the Server workloads (\Cref{fig:tlb}(b)).
This rate is consistent with their large instruction footprint (\Cref{obs:branch-footprint}),
but it stays 3.2--5.9$\times$ below that of the Server workloads.
A code page walk is in progress in 1.0--1.1\% of the cycles of OC\,+\,GLM and OC\,+\,Opus,
close to that of the Server workloads (1.2\%) (\Cref{fig:tlb}(d)).}

\approved{%
We conclude that \approved{(1) \workloads have a DRAM read bandwidth 12.5--21.4$\times$ lower than that of the Server workloads,}
\approved{and (2) the OpenCode harness raises the L2 load-MPKI and the data page walks, consistent with its larger Backend-bound share}.}

%% file: src/11b_proc_analysis.tex
\subsection{Process-Level Analysis} \label{sec:proc_analysis}

\subsubsection{\approved{CPU Work and Context Switches across the Harness and Tool Domains}} \label{sec:harness-tool}

\begin{figure}[htbp]
\figtop
\centering
\includegraphics[width=\columnwidth]{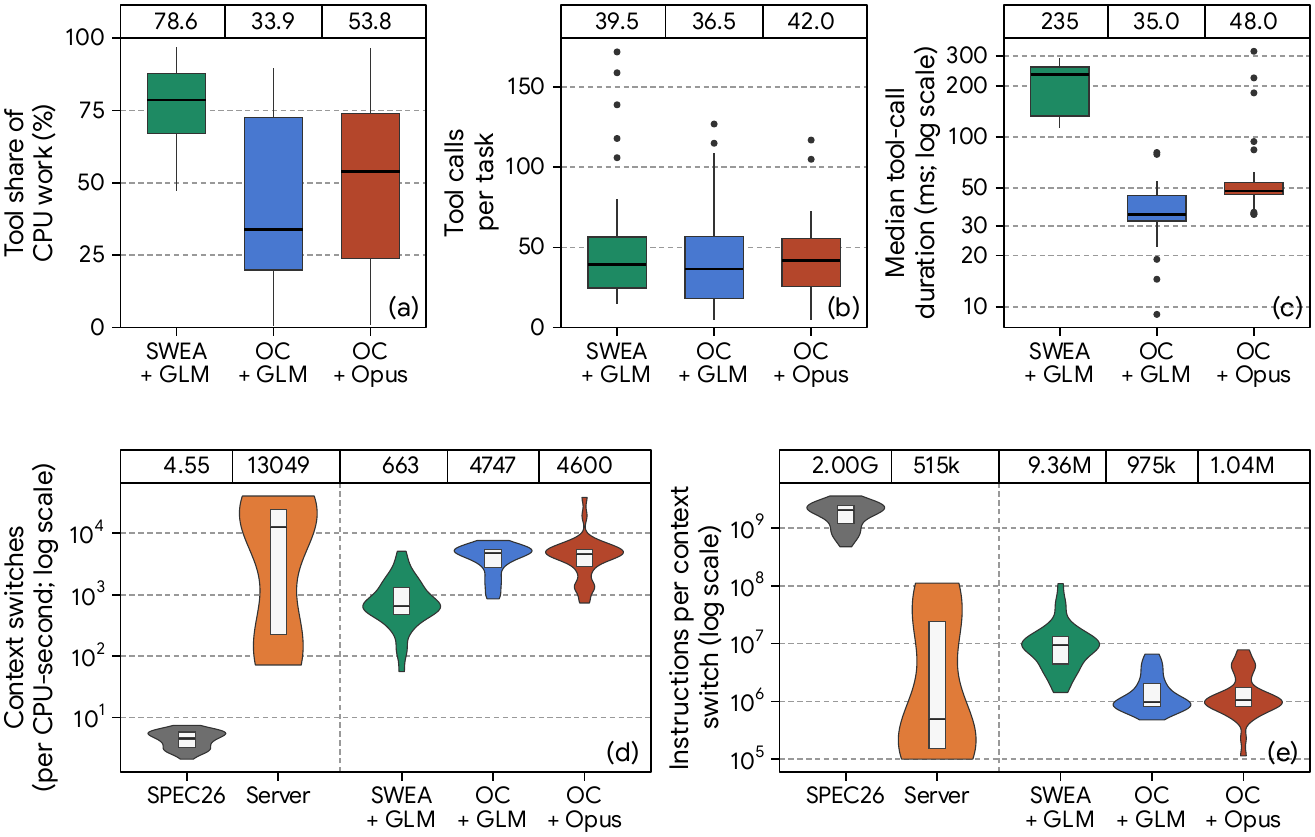}
\figcap
\caption{
\approved{CPU work and context switches on the x86 machine:
(a)--(c) tool work of the three \agents in live runs,
and
(d)--(e) context switches of \approved{the three \agents and the SPEC26 and Server workloads} in replay runs.
}
}
\figbot
\label{fig:context-switch}
\end{figure}

\approved{%
An \workload keeps the CPU busy for only 19.7--40.4\% of its \approved{E2E latency} \approved{in our live runs (median per \agent)}, %
because the harness waits for LLM responses for the rest of the time (\Cref{sec:motivation}).
To find how the harness and the tools share this CPU work\approved{, and how often the CPU switches among them,} we study \Cref{fig:context-switch}:
(a) the tool share (\Cref{obs:tma-model}),
(b) the tool calls per task,
(c) the median duration of a tool call,
(d) the context switches per CPU-second,
and (e) the instructions that execute between two context switches.
We make two key observations from \Cref{fig:context-switch}.}

\observation{\label{obs:work-split}
    \approved{The harness dictates how the CPU work of an \workload splits between the harness domain and the tool domain,
    and the LLM shifts this split.}
}

\approved{%
\begin{sloppypar}
\approved{The median tool share of a task is 78.6\% for SWEA\,+\,GLM},
against 33.9\% for OC\,+\,GLM and 53.8\% for OC\,+\,Opus (\Cref{fig:context-switch}(a)).
The three \agents make a similar \approved{median} number of tool calls per task (36.5--42.0, \Cref{fig:context-switch}(b)),
but a tool call of SWEA\,+\,GLM lasts 4.9--6.7$\times$ longer (234.6\,ms against 35.0--48.0\,ms, \Cref{fig:context-switch}(c)).
This is because SWE-Agent runs every tool call as a shell command in the task container.
In contrast, OpenCode runs many tool calls (e.g., reading, searching, and editing files) inside its own process,
so \approved{the CPU work of these tool calls} \approved{belongs to} the harness domain (\Cref{sec:sisyphus-domains}).
The LLM changes this split as well:
Opus~5 raises the tool share of OpenCode from 33.9\% to 53.8\%.
\approved{As a result, Opus~5 raises the Backend-bound share of some tasks and lowers it in others} (\Cref{obs:tma-model}).
\end{sloppypar}
}

\observation{\label{obs:ctx-switch}
    \approved{Agentic coding workloads switch context two to three orders of magnitude more often than the SPEC26 workloads,
    and thus execute correspondingly fewer instructions between two context switches.}
}

\approved{%
The \workloads switch context a median of 663 \approved{(SWEA\,+\,GLM)} to 4,747 \approved{(OC\,+\,GLM)} times per CPU-second, %
against 4.55 times for the SPEC26 workloads and 13,049 times for the Server workloads (\Cref{fig:context-switch}(d)).
Between two context switches, the \workloads execute a median of 975\,K--9.36\,M instructions,
against 2.00\,G for the SPEC26 workloads and 515\,K for the Server workloads (\Cref{fig:context-switch}(e)).
The harness dictates where in this range a workload lies.
OpenCode executes 975\,K--1.04\,M instructions \approved{between two context switches}, \approved{only 1.9--2.0$\times$ that of} the Server workloads (515\,K).
We attribute its frequent context switches to \approved{its in-process tools and its event-driven runtime,
which resumes on every completed I/O operation and every expired timer}.
SWE-Agent, on the other hand, executes 9.36\,M instructions \approved{between two context switches}, which is consistent with its longer tool calls (\Cref{fig:context-switch}(c)).
Because OpenCode switches context about every million instructions,
the harness, the tools, and the kernel share the BTB and the L1I within short time intervals.}

\approved{%
We conclude that \workloads switch context significantly more often than the SPEC26 workloads,
which further exacerbates \approved{the frontend bottlenecks} (\Cref{obs:btb-capacity}).}

\subsubsection{\approved{Effect of Core Count and SMT}} \label{sec:smt}

\begin{figure}[htbp]
\figtop
\centering
\includegraphics[width=\columnwidth]{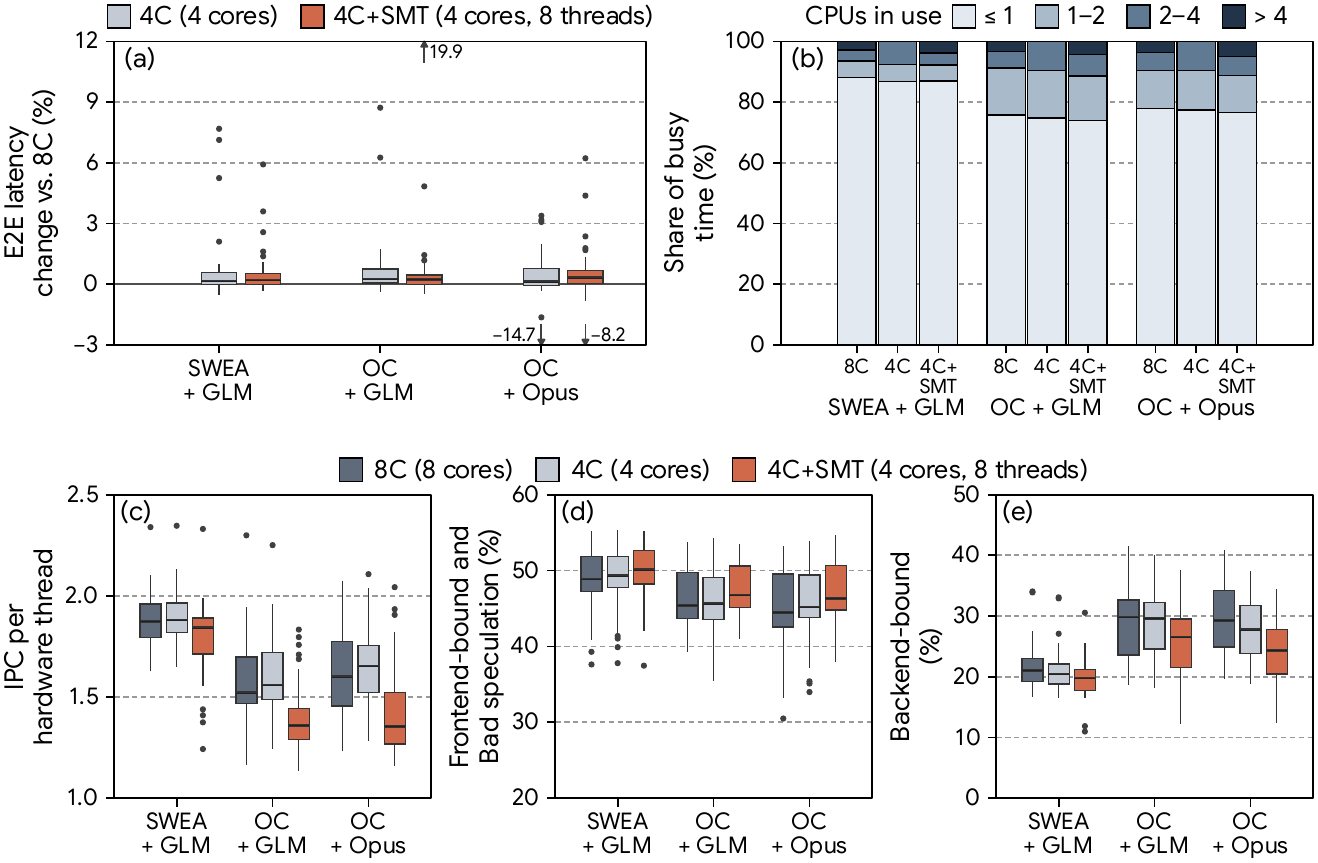}
\figcap
\caption{
\approved{The three \agents in 8C, 4C, and 4C+SMT on the x86 machine:
(a) \approved{change of} the E2E latency of each task against 8C,
(b) share of the busy time by the number of CPUs in use (mean over the tasks; a CPU is a hardware thread),
(c) IPC per hardware thread, (d) Frontend-bound and Bad speculation share, and (e) Backend-bound share.
}
}
\figbot
\label{fig:smt_deltas}
\end{figure}

\approved{%
To find whether more cores or \approved{SMT} help \workloads,
we replay the same trajectories of the three \agents in three configurations:
8C (eight cores with one hardware thread each),
4C (four cores with one hardware thread each),
and 4C+SMT (the same four cores with two hardware threads each).
A replay run keeps the recorded latency of every LLM call (\Cref{sec:sisyphus-replay}),
so a change of the E2E latency comes from the CPU configuration alone.
The comparison of 4C with 8C isolates the effect of halving the cores,
and the comparison of 4C+SMT with 4C isolates the effect of SMT at the same number of cores.
We call a 100~ms window \emph{busy} when the workload uses the CPU for at least 2~ms in it.
The number of CPUs in use in a busy window is the average number of CPUs (i.e., hardware threads) that run the workload during that window
(e.g., a window in which a single CPU runs the workload for 30~ms has 0.3 CPUs in use).
\Cref{fig:smt_deltas} shows
(a) the change of the E2E latency of each task against 8C,
(b) how the busy time of a task splits by the number of CPUs in use,
(c) the IPC per hardware thread,
(d) the Frontend-bound and Bad speculation share,
and (e) the Backend-bound share.
We make two key observations \approved{from \Cref{fig:smt_deltas}}.}

\observation{\label{obs:smt-e2e}
    \approved{Agentic coding workloads run on at most one CPU for most of their busy time.
    As such, neither halving the cores nor SMT significantly changes their E2E latency.}
}

\approved{%
Across the three \agents, the median change of the E2E latency against 8C %
is 0.1--0.3\% (at most 8.7\%) with 4C and 0.2--0.3\% (at most 19.9\%) with 4C+SMT (\Cref{fig:smt_deltas}(a)).
\approved{These median changes are as small as the variation between two replay runs of the same trajectory (0.1--0.5\%), and the largest changes come from two trajectories whose replay runs at 8C already differ by 17.3\% and 53.2\%.}
The CPU configuration has a small impact on the E2E latency for two reasons.
First, these workloads run on at most one CPU for most of their busy time.
With 8C, they do so for 75.8--88.1\% of their busy time,
and they run on more than four CPUs for only 2.9--3.6\% of it (\Cref{fig:smt_deltas}(b)).
Thus, they rarely need more than the four cores of 4C,
and the second hardware thread that SMT adds to each core \approved{is rarely busy}.
Second, an \workload keeps the CPU busy for only 19.7--40.4\% of its E2E latency,
because the harness waits for LLM responses for the rest of the time (\Cref{sec:harness-tool}).
Thus, \approved{the CPU configuration} affects only this fraction of the E2E latency.}

\approved{%
\approved{However, a few tasks of each \agent slow down by more than 1\% with 4C.}
\approved{Most of these tasks} have periods in which they run on more than four CPUs,
and four cores take longer to finish this parallel work.
For example, \texttt{axum-1730} with \approved{SWEA\,+\,GLM} slows down by 7.7\% with 4C,
but by only 3.6\% with 4C+SMT,
because the second hardware thread of each core runs part of the parallel work.}

\observation{\label{obs:smt-shift}
    \approved{SMT lowers the IPC per hardware thread of \workloads, and the harness dictates by how much.}
}

\approved{%
From 4C to 4C+SMT, the IPC per hardware thread of a task falls by a median of 2.7\% for SWEA\,+\,GLM,
but by 10.4\% for OC\,+\,GLM and 12.3\% for OC\,+\,Opus (\Cref{fig:smt_deltas}(c)).
\approved{We attribute this drop to the larger share of busy time in which OpenCode runs on more than one CPU,
where the two hardware threads of a core can compete.}
With 4C+SMT, OpenCode spends 23.5--26.0\% of its busy time on more than one CPU,
against only 13.0\% for SWE-Agent (\Cref{fig:smt_deltas}(b)).
SMT also moves Top-Down slots from the Backend-bound category toward the frontend.
The Backend-bound share of a task falls by a median of 0.9--3.1~pp (\Cref{fig:smt_deltas}(e)),
and the Frontend-bound and Bad speculation share rises by a median of 0.4--1.1~pp (\Cref{fig:smt_deltas}(d)),
\approved{in nearly every task of each \agent}.
We attribute the lower Backend-bound share to the second hardware thread of a core,
which issues micro-ops while the first thread waits for memory.
However, the two threads share the frontend of the core,
which is already the main bottleneck of these workloads (\Cref{sec:branch}).}

\approved{%
We conclude that
(1) neither halving the cores nor SMT significantly changes the E2E latency of \workloads, because the CPUs stay underutilized,
and (2) \approved{SMT lowers the IPC per hardware thread of \workloads, and the harness dictates by how much}.
}

%% file: src/11c_arch_analysis.tex
\subsection{\approved{ISA-Level Analysis}} \label{sec:isa_analysis}

\begin{figure}[htbp]
\figtop
\centering
\includegraphics[width=\columnwidth]{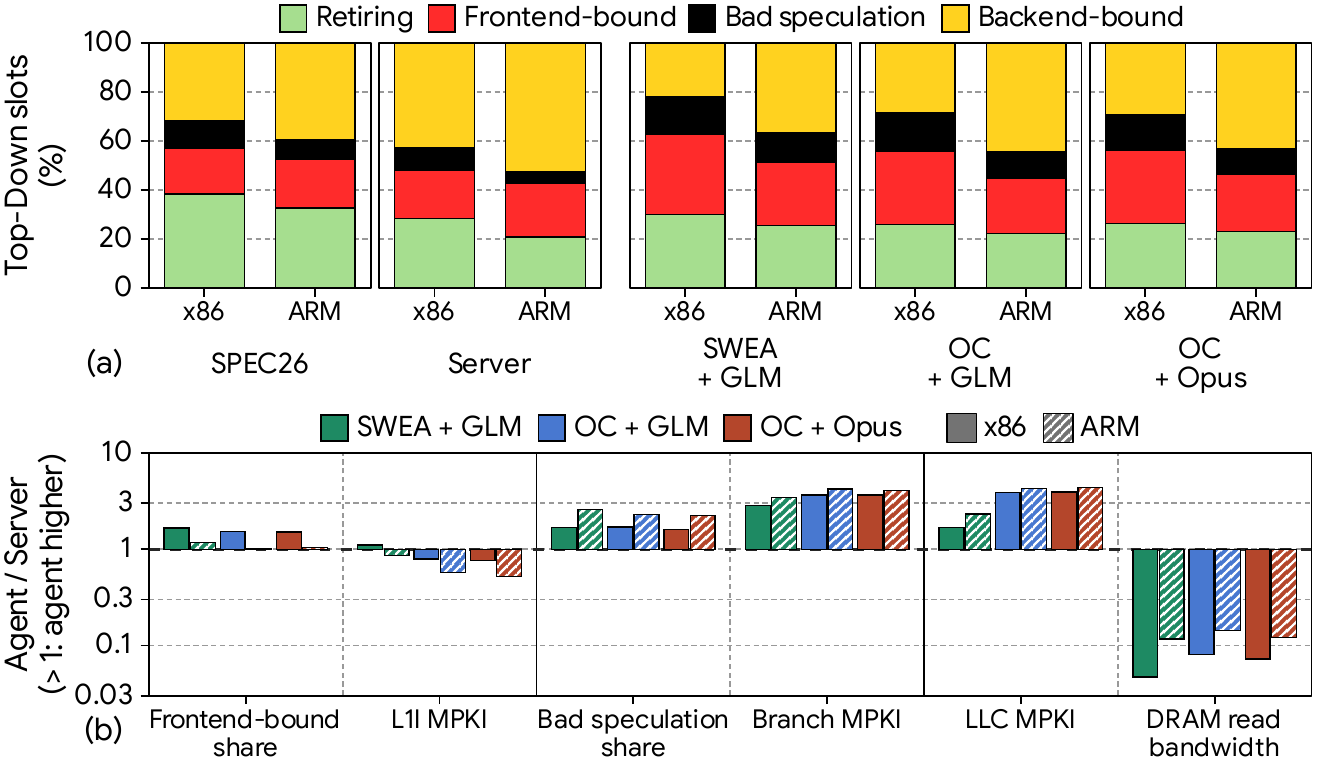}
\figcap
\caption{
\approved{The five workload \approved{types} on the x86 and ARM machines:
(a) Top-Down level-1 breakdown, and
(b) ratio of each metric of each \agent to that of the Server workloads on the same machine (log scale).}
}
\figbot
\label{fig:isa}
\end{figure}

\approved{%
To find whether the bottlenecks of \workloads depend on the \approved{ISA},
we run the three \agents and the SPEC26 and Server workloads on the ARM machine\approved{, which differs from the x86 machine in both the ISA and the microarchitecture} (\Cref{tab:machines}).
The absolute IPC and MPKI of the two machines \approved{are not comparable, because the machines differ in}
the ISA and the pipeline width (10 Top-Down slots per cycle on ARM against 6 on x86).
Thus, we compare the two machines only through metrics that we compute within each machine:
the Top-Down level-1 breakdown of each workload \approved{type (i.e., the \workloads of each \agent, the SPEC26 workloads, and the Server workloads)},
and the ratio of \approved{a} metric of each \agent to that of the Server workloads on the same machine.
We do not compare the BTB, L2, and page-walk metrics across the two machines, because the two machines count them with different events.
\Cref{fig:isa} shows (a) the Top-Down level-1 breakdown of the five workload \approved{types} on both machines,
and (b) the ratio of six metrics of each \agent to those of the Server workloads.
We make four key observations \approved{from \Cref{fig:isa}}.}

\observation{\label{obs:isa-backend}
    \approved{Every workload \approved{type} has a larger Backend-bound share on the ARM machine than on the x86 machine,
    and \workloads show the largest increase.}
}

\approved{%
From x86 to ARM, the Backend-bound share rises by 7.9~pp for the SPEC26 workloads and by 10.0~pp for the Server workloads,
against 14.0--16.1~pp for the \workloads (\Cref{fig:isa}(a)).
Two changes \approved{account for} this rise.
First, in every workload \approved{type}, the Retiring share falls by 3.2--7.7~pp and the Bad speculation share falls by 3.1--5.0~pp.
Because \approved{both changes are} common to every workload \approved{type}, \approved{they are} a property of the machine.
Second, only the Frontend-bound share of \workloads falls (by 6.6--7.5~pp),
while that of the SPEC26 and Server workloads rises (by 0.9~pp and 2.3~pp).
\approved{We attribute this difference to the larger L1I of the ARM machine} (\Cref{obs:isa-split}).}

\observation{\label{obs:isa-frontend}
    \approved{\approved{On} the ARM machine, \workloads spend 1.2--1.4$\times$ more Top-Down slots in the Frontend-bound and Bad speculation categories
    than the SPEC26 and Server workloads.}
}

\approved{%
On the ARM machine, Frontend-bound and Bad speculation together take 33.3--38.0\% of the Top-Down slots of the \workloads,
against 27.7\% for the SPEC26 workloads and 26.7\% for the Server workloads (\Cref{fig:isa}(a))\approved{, that is, 1.2--1.4$\times$ more}.
On the x86 machine, \approved{this ratio} is 1.5--1.7$\times$ (\Cref{obs:tma-frontend}).
Thus, the ARM machine \approved{narrows this gap but does not close it}.}

\observation{\label{obs:isa-split}
    \approved{On the ARM machine, the Frontend-bound share of \workloads comes close to that of the Server workloads,
    but their Bad speculation share does not.
    \approved{As such, branch prediction is a fundamental frontend bottleneck of \workloads \approved{on both ISAs}.}}
}

\approved{%
\approved{The Frontend-bound share of \workloads \emph{falls} from 1.5--1.7$\times$ that of the Server workloads on the x86 machine to 1.0--1.2$\times$ on the ARM machine.}
\approved{In contrast, their Bad speculation share \emph{rises} from 1.6--1.7$\times$ to 2.2--2.6$\times$ that of the Server workloads} (\Cref{fig:isa}(b)).
Two frontend structures explain this split.
First, the L1I of the ARM machine is twice as large as that of the x86 machine (64\approved{\,}KB against 32\approved{\,}KB).
From x86 to ARM, the L1I MPKI of these workloads falls by 37.0--45.4\%, but that of the Server workloads falls by only 18.8\%.
\approved{A larger L1I lowers the Frontend-bound share of \workloads relative to the Server workloads, but not their Bad speculation share.}
Second, \approved{the gap in branch MPKI widens on the ARM machine:} \approved{their} branch MPKI is 3.4--4.2$\times$ that of the Server workloads on ARM, against 2.8--3.7$\times$ on x86.}

\observation{\label{obs:isa-memory}
    \approved{The memory-side and harness observations of \Cref{sec:uarch_analysis} \approved{also} apply to the ARM machine.}
}

\approved{%
First, on the ARM machine, \workloads use 7.0--8.6$\times$ less DRAM read bandwidth than the Server workloads
(12.5--21.4$\times$ on x86, \Cref{obs:dram-idle}),
and their LLC \approved{load-MPKI} is 2.3--4.4$\times$ that of the Server workloads (1.7--3.9$\times$ on x86\approved{;} \Cref{fig:isa}(b)).
Second, the harness still dictates the Backend-bound share:
OpenCode has a 6.7--8.0~pp larger Backend-bound share than SWE-Agent on ARM, against 6.7--7.4~pp on x86 (\Cref{fig:isa}(a)).
On ARM, OpenCode causes 2.8--3.0$\times$ more data page walks per kilo-instruction than SWE-Agent (not shown here),
\approved{as on the x86 machine} (\Cref{obs:tlb}).}

\approved{%
We conclude that
(1) the larger Backend-bound share on the ARM machine is mostly a property of the machine,
and (2) \approved{branch prediction is a fundamental frontend bottleneck of \workloads \approved{on both ISAs}}.}

%% file: src/11d_implications.tex
\subsection{\approved{Implications for Future CPUs}} \label{sec:implications}
\begin{sloppypar}%

\approved{%
Based on our observations in~\Cref{sec:uarch_analysis,sec:proc_analysis,sec:isa_analysis}, we draw five key implications for the design of future CPUs.
\approved{Implications 1 to 3 shorten the E2E latency of a single \workload,
Implication 4 raises the number of \workloads that a server hosts\approved{, and Implication 5 concerns harness design and CPU benchmarks}.}
}

\approved{%
\implication{1}{Improve the branch prediction \approved{unit} first.}
Agentic coding workloads stress all three parts of the branch prediction \approved{unit}:
the conditional branch predictor, the BTB, and the indirect branch predictor.
First, they mispredict branches 2.8--3.7$\times$ more often than the Server workloads on the x86 machine (\Cref{obs:branch-mpki})
and 3.4--4.2$\times$ more often on the ARM machine (\Cref{obs:isa-split}).
\approved{On the x86 machine, branch mispredictions alone take 14.3--15.2\% of their Top-Down slots, against 10.5\% for the SPEC26 workloads and 8.8\% for the Server workloads.}
Mispredicted conditional branches account for 79.6--94.7\% of these mispredictions on the x86 machine.
\approved{Both the harness and the tools cause these mispredictions (\Cref{obs:branch-mpki}).}
Second, even a \approved{12,288-entry} BTB that always held their hottest branches would cover only 87.1--88.6\% of their \approved{non-return} taken branches\approved{,
against 99.7\% for the Server workloads} (\Cref{obs:btb-capacity}).
Third, an indirect branch of these workloads jumps to a median of 12.9--14.5 distinct targets,
against 1.35 for the SPEC26 workloads (\Cref{obs:btb-capacity}).

\approved{Top-Down analysis estimates the gain of a perfect branch predictor.
Recovering the slots lost to branch mispredictions would shorten the CPU execution time of the median task by 14.8--15.5\%,
and removing the fetch stalls that follow these mispredictions would raise this gain further.
This gain matters more for the E2E latency as LLM serving becomes faster:
it is 2.7--6.0\% of the E2E latency of the median task in our live runs, but 7.7--8.7\% with the fastest LLM provider of \Cref{sec:motivation}.}
Therefore, architects should first improve the branch prediction \approved{unit}, especially the conditional branch predictor,
because branch prediction is a fundamental frontend bottleneck of \workloads \approved{on both ISAs}.}

\approved{%
\implication{2}{Run the harness and the tools on separate cores.}
The \approved{12,288-entry} BTB of our x86 machine covers 95.0--99.9\% of the \approved{non-return} taken branches of the harness alone
and 93.4--95.6\% of those of the tools alone,
but only 87.1--88.6\% of all \approved{non-return} taken branches of an \workload \approved{(\Cref{obs:btb-capacity}).
This is because the harness, the tools, and the kernel share one BTB.}
At the same time, an \workload runs on at most one CPU for most of its busy time,
\approved{so the other cores stay idle} (\Cref{obs:smt-e2e}).
Thus, we expect that running the harness and the tools on separate cores reduces the BTB misses of \workloads without new hardware.
\approved{Under the same whole-run bound as \Cref{fig:branch_scatter}(d), one 12,288-entry BTB per domain would remove 23.9--50.3\% of the uncovered non-return taken branches of the median task.
The rest remains because the footprint of each domain alone still exceeds the BTB in some tasks, which a larger BTB (Implication~1) or the mechanisms below address.}
\approved{On a server that hosts several \workloads, the same idea assigns the harnesses of all workloads to one group of cores
and their tools to another group, so that each core runs the code of only one domain.}
A core that still runs several domains needs a BTB that keeps or prefetches the entries of a process across a context switch~\cite{burcea2009phantom, kaynak2015confluence, kumar2017boomerang, kumar2018shotgun, khan2021twig, song2022thermometer, schall2022lukewarm, Asheim2022Impact, schall2023warming},
because \workloads switch context two to three orders of magnitude more often than the SPEC26 workloads (\Cref{obs:ctx-switch}).}

\approved{%
\approved{\implication{3}{Strengthen the frontend of a single thread before adding SMT or cores.}}
SMT does not shorten the E2E latency of an \workload (\Cref{obs:smt-e2e}),
and its second hardware thread shares the frontend structures that limit the first \approved{hardware thread} (\Cref{obs:smt-shift}).
Halving the cores does not significantly change the E2E latency either,
because an \workload runs on at most one CPU for most of its busy time (\Cref{obs:smt-e2e}).
The importance of a fast single thread grows as LLM serving becomes faster:
from the slowest to the fastest provider, the median CPU share of the E2E latency increases
from \approved{13.1}\% to \approved{67.3}\% under \approved{SWEA\,+\,GLM} and from \approved{26.2}\% to \approved{50.3}\% under \approved{OC\,+\,GLM} (\Cref{sec:motivation}).
\approved{Therefore, future CPUs for \workloads should spend their resources on the frontend capacity of a single thread
\approved{before} SMT or more cores.}}

\approved{%
\implication{4}{Host several agentic coding workloads per server.}
\approved{A server can host several \workloads at the same time, for two reasons.
First, an \workload keeps a median of 0.5--0.7 CPUs busy during its busy time,
so it uses 12.5--21.4$\times$ and 7.0--8.6$\times$ less DRAM read bandwidth than a Server workload on the x86 and ARM machines (\Cref{obs:dram-idle,obs:isa-memory}).
Second, it keeps the CPU busy for only 19.7--40.4\% of its E2E latency (\Cref{sec:harness-tool}).
Averaged over its E2E latency, it uses a median of only 0.3 CPUs and 0.09--0.14\,GB/s of DRAM read bandwidth.
Assuming no interference, about 27 such workloads saturate the eight measured cores of our x86 machine
while using only 0.8--1.2\% of its peak DRAM bandwidth (307.2\,GB/s).
Thus, the cores, not the memory bandwidth, bound how many \workloads a server hosts.
SMT can further raise this number, but it lowers the per-thread performance that Implication 3 asks for} (\Cref{obs:smt-shift}).
}

\approved{%
\approved{\implication{5}{Treat the harness as a first-order design target, and include it in CPU benchmarks.}}
\approved{The harness dictates seven properties of an \workload:
(1) how its CPU work splits between the harness domain and the tool domain (\Cref{obs:work-split}),
(2) its Backend-bound share (\Cref{obs:tma-model,obs:isa-memory}),
(3) its micro-op cache coverage (\Cref{obs:dsb}),
(4) its L2 miss rate (\Cref{obs:cache-fit}),
(5) its page walks (\Cref{obs:tlb}),
(6) its context-switch rate (\Cref{obs:ctx-switch}),
and (7) its IPC loss under SMT (\Cref{obs:smt-shift}).}
This leads to two consequences.
First, the developers of a harness can reduce the CPU bottlenecks of their \approved{harness} in software
(e.g., with a better code layout or fewer context switches).
\approved{Second, architects who evaluate a new CPU need \workloads with more than one harness in their benchmark suite,
because the SPEC26 workloads \approved{do not represent} the bottlenecks of these workloads:}
the median IPC of \workloads is 1.5--2.1$\times$ lower than that of the SPEC26 workloads (\Cref{obs:ipc-low}),
and \workloads spend 1.5--1.7$\times$ more of their Top-Down slots in the Frontend-bound and Bad speculation categories
than the SPEC26 and Server workloads (\Cref{obs:tma-frontend}).}
\end{sloppypar}

%% file: src/13other_related.tex
\section{\approved{Other Related Works}} \label{sec:other_related}

\approved{%
\paraheading{CPU Execution in AI Applications.} 
Several prior works characterize how AI applications use datacenter CPUs~\cite{hauswald2015sirius, gupta2019architectural, jain2023optimizing, richins2020missing, richins2021ai}. 
Richins et al.~\cite{richins2020missing, richins2021ai} show that an AI-centric edge video analytics application 
relies heavily on pre- and post-processing code that executes on general-purpose CPUs, 
and that storage and network bandwidth become the bottleneck as AI acceleration increases. 
In these applications, the CPU executes either the AI model itself~\cite{gupta2019architectural, jain2023optimizing} 
or a fixed pre- and post-processing pipeline around it~\cite{richins2020missing, richins2021ai}. 
In contrast, in an agentic coding workload, the LLM decides at run time which programs the CPU executes 
(i.e., the harness and the tools that it invokes), 
and thus the CPU work changes from one LLM call to the next.}

\approved{%
\paraheading{CPU Workload Characterization.} 
Many prior works characterize the microarchitectural behavior of conventional CPU workloads, including 
SPEC CPU benchmarks~\cite{phansalkar2007analysis, panda2018wait, limaye2018workload, kashyap2026performance},
\approved{database workloads~\cite{ranganathan1998performance, barroso1998memory, lo1998analysis, ailamaki1999dbmss, Sirin2017methodology, Sirin2020Micro, sirin2021microarchitectural, sen2023microarchitectural},}
warehouse-scale and scale-out datacenter applications~\cite{warehouse, gonzalez2023profiling, cloudsuite, ferdman2012quantifying, yasin2014deep, ayers2018memory, wang2014bigdatabench},
microservices~\cite{gan2019open, gan2018architectural, sriraman2018usuite, sriraman2019softsku, sriraman2020accelerometer},
serverless functions~\cite{shahrad2019architectural, shahrad2020serverless, ustiugov2021benchmarking, schall2022lukewarm, schall2023warming}\approved{,
consumer-device workloads~\cite{boroumand2018google, deoliveira2021optane},
and the memory behavior of data-intensive applications~\cite{ghose2019demystifying, oliveira2021damov}}.
\approved{Other works characterize workloads beyond the CPU,
such as neural network inference on edge accelerators~\cite{boroumand2021google}
and memory-bound workloads, including sparse linear algebra and machine learning, on real processing-in-memory systems~\cite{gomez2021benchmarkingcut, gomez2022benchmarking, giannoula2022sparsep, gomez2023evaluating}.} %
In \approved{all} these workloads, the application code (or the mix of requests) determines which programs \approved{run}.
In contrast, in an agentic coding workload, the LLM decides at run time which programs the CPU executes, 
and two runs of the same task can execute different programs. 
We compare agentic coding workloads against SPEC CPU 2026 and server workloads in \Cref{sec:uarch_analysis}.}

\approved{%
\paraheading{Record-and-Replay and Sampling.} 
Record-and-replay tools replay the execution of a program for debugging and analysis~\cite{ocallahan2017engineering, patil2010pinplay}, 
and sampling techniques select representative regions of a program for simulation~\cite{sherwood2002automatically, wunderlich2003smarts, flexus}. 
Some harnesses (e.g., SWE-Agent~\cite{yang2024sweagent}) can record and replay the LLM responses of a run. 
Sisyphus differs from these works in three ways. 
First, Sisyphus replays an agent at the boundary of LLM calls and re-executes the CPU work of every tool call on a real CPU. 
Second, Sisyphus records live runs with real LLM providers across different harnesses. 
Third, Sisyphus measures the CPU work of the harness and that of the tools separately.
}

\approved{%
\paraheading{Agentic Workload Studies.}
Li et al.~\cite{li2026spec} find that an agentic pipeline falls inside the behavioral spread of SPEC CPU2026.
Their pipeline runs only the Python orchestration of short coding and question-answering tasks, whereas our workloads run production harnesses together with the builds, tests, and searches of real repositories.
A trace study of GitHub Copilot's coding agent~\cite{liu2026agentic} characterizes how long the GPU cache and the tool containers stay idle between LLM calls, whereas we characterize the CPU execution between these calls.}

\approved{%
\paraheading{Frontend Stalls in Datacenter Applications.} 
Many prior works propose mechanisms to reduce frontend stalls in datacenter applications, 
such as instruction prefetching, instruction cache replacement, branch target buffer prefetching and replacement, and branch misprediction elimination~\cite{asmdb, khan2020ispy, khan2021ripple, khan2021twig, song2022thermometer, khan2022whisper, schall2023warming, Zhang2025HierarchicalPA}. 
Our characterization of agentic coding workloads can guide the design of such mechanisms.}

\approved{%
\paraheading{LLM Serving.} 
Many prior works make LLM serving faster on accelerators (e.g., by splitting the prefill and decode phases of LLM inference across machines)~\cite{patel2024splitwise, zhong2024distserve}. 
As LLM serving becomes faster, the CPU share of the E2E latency of an agentic coding workload increases (\Cref{sec:motivation}).}

%% file: src/14conclusion.tex
\section{Conclusion}

\approved{%
We introduce Sisyphus, an infrastructure that replays \workloads for microarchitectural profiling on real CPUs.
Sisyphus provides reproducible and repeatable executions of \workloads across different harnesses.
Using Sisyphus, we perform a large-scale microarchitectural characterization study
across $36$ tasks, two harnesses, two LLMs, and two types of high-performance CPUs (x86 and ARM),
which leads to 19 key observations and five implications for the design of future CPUs.
We highlight four key observations.
First, agentic coding workloads spend 1.5--1.7$\times$ more of their Top-Down slots in the Frontend-bound and Bad speculation categories
than the SPEC26 and Server workloads.
Second, branch prediction is a fundamental frontend bottleneck of \workloads \approved{on both ISAs}.
Third, both the harness and the LLM change the microarchitectural bottlenecks of an \workload.
Fourth, agentic coding workloads run on at most one CPU for most of their busy time.
As such, neither halving the cores nor SMT significantly changes their E2E latency.
As LLM serving becomes faster, we believe and hope that Sisyphus and our observations inspire future works on next-generation CPU design for \approved{\workloads}.
\opensourcesentence}

%% file: src/15ack.tex
\section*{Acknowledgments}
\approved{We thank all members of the Frontier Systems Architecture Research Group at Huawei Switzerland and the SAFARI Research Group at ETH Zurich for providing a stimulating intellectual environment and early feedback on this paper.}

%% file: src/bibliography.tex
\bibliographystyle{IEEEtranS}
\bibliography{refs,refs-more}